\documentclass[11pt]{article}

\usepackage[latin1]{inputenc}
\usepackage{authblk}
\usepackage{amstext,amsmath,amssymb,amsfonts,bbm,amsmath,amsthm}
\usepackage{extarrows}
\usepackage{xcolor} 
\usepackage[lmargin=50pt,rmargin=60pt,tmargin=60pt,bmargin=65pt]{geometry}
\usepackage[colorlinks, linkcolor=blue, citecolor=purple, urlcolor=blue]{hyperref}
\usepackage[width=.9\textwidth]{caption} 
\usepackage{color} 
\usepackage{graphicx} 
\usepackage{braket} 
\usepackage{slashed} 
\usepackage{dsfont} 
\usepackage{bm}
\usepackage{cite}

\usepackage{tikz}
\usetikzlibrary{calc}

\allowdisplaybreaks[4]

\usepackage{float}  
\usepackage{subfig}

\DeclareMathOperator{\Tr}{Tr}

\newcommand{\be}{\begin{equation}}
\newcommand{\ee}{\end{equation}} 

\newcommand{\f}{\frac}
\newcommand{\p}{\partial}

\newcommand{\dd}{{\rm d}^d}
\newcommand{\diff}{{\rm d}}

\numberwithin{equation}{section}

\newtheorem{theorem}{Theorem}
\newtheorem{corollary}{Corollary}

\theoremstyle{remark}

\let\a=\alpha \let\b=\beta  \let\g=\gamma  \let\d=\delta  
       \let\k=\kappa \let\l=\lambda
\let\m=\mu              \let\r=\rho 
\let\s=\sigma    \let\vph=\varphi  
    
\let\G=\Gamma \let\D=\Delta   \let\L=\Lambda \let\X=F
         
  \let\eps=\epsilon

\newcommand{\nb}{\bar{n}}

\newcommand{\cF}{\mathcal{F}}
\newcommand{\cG}{\mathcal{G}}
\newcommand{\cH}{\mathcal{H}}

\newcommand{\cL}{\mathcal{L}}

\newcommand{\cP}{\mathcal{P}}
\newcommand{\cR}{\mathcal{R}}

\newcommand{\cU}{\mathcal{U}}

\newcommand{\cZ}{\mathcal{Z}}

\DeclareMathOperator{\im}{\mathrm{i}}

\newcommand{\bmx}{\bm{x}}

\allowdisplaybreaks[4]

\begin{document}

\title{\bf Tropicalization and functional renormalization group}

\author{Dario Benedetti}

\affil{\normalsize \it 
 CPHT, CNRS, \'Ecole polytechnique, Institut Polytechnique de Paris, 91120 Palaiseau, France
  \authorcr  email: dario.benedetti@polytechnique.edu  \authorcr \hfill}

\date{}

\maketitle

\hrule\bigskip

\begin{abstract}
Tropicalization of scalar field theory amounts to replacing the Symanzik polynomials appearing in the parametric representation of Feynman integrals with their so-called tropical approximation, where the sum is replaced by a maximization.
In a recent work \cite{Borinsky:2025stz}, Borinsky has shown that such a tropicalized theory can be obtained via a double-scaling limit of a long-range version of the scalar field theory, and that the resulting effective action satisfies a partial differential equation that is reminiscent of the Wetterich equation in the local potential approximation (LPA) with Litim cutoff.
Here, we clarify the relation between the Borinsky and LPA equations, 
we prove from the full Wetterich equation that, under mild conditions on the infrared cutoff, the LPA becomes exact in the tropical limit, and we explain why the specific form of the LPA found by Borinsky arises in the process.
\end{abstract}

\hrule\bigskip

\tableofcontents

\section{Introduction}
\label{sec:intro}

The functional renormalization group (FRG) is a rather universal tool for studying field theories. Through the lens of a practical formulation of Wilson's renormalization group \cite{Wilson:1973jj,Delamotte:2007pf,Rosten:2010vm}, the FRG allows one to approach scaling phenomena in phase transitions, high energy physics, condensed matter and more. We refer to \cite{Dupuis:2020fhh} for a general review and further references.

As for any technique applied to non-integrable field theories, a crucial aspect of FRG studies is about trying to develop controllable approximations and understanding their limits of applicability.
To that end, it is important to have at one's disposal models for which such approximations are exact in some limit, so that the physical meaning and mathematical justification behind such approximations can become more transparent. Moreover, the limit procedure can possibly help us identify a valid expansion parameter for systematic improvements.
The main example in FRG is provided by the local potential approximation (LPA). The LPA amounts to a dramatic simplification, as it turns a functional equation such as the Wetterich equation \cite{Wetterich:1992yh,Morris:1993qb} into a standard partial differential equation for a function of the field, i.e.\ the potential. For this reason, the LPA is widely used as a first approximation   (e.g.\ \cite{Morris:1994ki,Morris:1994ie,Litim:2001up,Litim:2002cf,Ballhausen:2003gx,Codello:2012sc,Codello:2012ec,Codello:2014yfa,Hellwig:2015woa,Mandric:2023hlb}).\footnote{See also \cite{Hasenfratz:1985dm,Felder:1987,Ball:1994ji,Zumbach:1994vg,Comellas:1997tf} for older studies of the LPA in the context of the Polchinski and Wegner-Houghton equations.}
The LPA is regarded as the starting point of a derivative expansion, where the proper vertices of the theory are expanded in powers of momenta. However, in general such expansion is not associated in any obvious way to a small parameter of the theory, and in particular the LPA does not have a neat interpretation as a limiting case of a class of models.\footnote{It has been argued in \cite{Balog:2019rrg,DePolsi:2020pjk} that the derivative expansion for scalar fields has an intrinsic small parameter of order $1/4$, such that the convergence radius is $p^2/\k^2\sim 4$. However, the convergence argument is limited to vertices of low order, as at higher orders the derivative expansion is only asymptotic \cite{Morris:2026dlq}. In any case, $1/4$ is a non-tunable and dimension-independent parameter, hence it cannot be used to project the flow onto the LPA in some limit.}
One exception is provided by the large-$N$ limit of $O(N)$ models, for which it is known that the LPA becomes exact \cite{DAttanasio:1997yph}. On the other hand, in such a limit, the LPA equation also gets further simplified \cite{Tetradis:1993ts,Tetradis:1995br,Litim:2016hlb}, as the part of the equation containing the second derivative of the potential drops out, and this has the drawback of making the limit rather singular \cite{Juttner:2017cpr,Yabunaka:2018mju,Yabunaka:2021fow}. For the same reason, the structure of the resulting large-$N$ LPA equation is rather different from that of the standard LPA employed for the $\mathbb{Z}_2$ universality class, corresponding to $N=1$.
The scope of this paper is to show that an alternative realization of the full LPA as an exact limit is provided by the tropical limit of scalar field theory, even at $N=1$. 

The tropical limit (or tropicalization) of Feynman integrals was introduced by Panzer in \cite{Panzer:2019yxl} and further exploited in \cite{Borinsky:2020rqs,Borinsky:2023jdv,Balduf:2023ilc,Borinsky:2025asc,Salvatori:2025oib,Giroux:2026tgd,Borinsky:2026sof,Moult:2026jol} as the basis for efficient numerical methods.
In this context, tropicalization appears as the replacement of the Symanzik polynomials, that are associated to a given Feynman integral in parametric representation (e.g.\ \cite{Bogner:2010kv,Weinzierl:2022eaz}), with their tropicalized version, where the sum is replaced by maximization.
Such type of replacement of the standard operations is at the heart of tropical geometry (e.g.\ \cite{Mikhalkin2006Tropical,MaclaganSturmfels2015}) and its many applications (see for example \cite{Tourkine:2013rda,Cachazo:2019ngv,Drummond:2019cxm,Arkani-Hamed:2019mrd,Arkani-Hamed:2022cqe,Arkani-Hamed:2024vna,Salvatori:2024nva} for some applications in high-energy physics).

More recently, Borinsky \cite{Borinsky:2025stz} has proven two important results in tropicalized quantum field theory:
\begin{enumerate}
\item the tropicalization of Feynman integrals for a scalar field theory can be obtained as the double-scaling limit (hereafter called \emph{tropical limit}) 
\be
d,\xi\to 0^+\;, \quad \f{d}{\xi} = D> 0\;,
\ee
of the perturbative expansion of a $d$-dimensional long-range field theory with bare action
\be \label{eq:Sxi}
S[\vph] =  \int_{\mathbb{R}^{d}} {\rm d}^{d} x \left( \f12 \vph (-\p^2 + \k^2 )^\xi \vph +U(\vph) \right) \;.
\ee
Notice that while a field theory at precisely  $d= 0$ is usually defined as a purely combinatorial theory with no divergences (the functional integral reduces to an ordinary Lebesgue integral and the Feynman expansion reduces to a combinatorial problem), and the theory at $\xi=0$ is instead non-renormalizable for any fixed $d>0$, the combined limit leads to a nontrivial theory where one has to employ the usual renormalization techniques, as we will discuss below.

\item The interacting part of the full 1PI effective action  $\G[\phi]$ of the theory \eqref{eq:Sxi}, with bare potential $U(\vph) = \sum_{n\geq 2} \k^{d-n\D_\phi} \f{\l_n}{n!}  \vph^n$, where $\D_\phi= \xi \f{D-2}{2}$, in the tropical limit reduces to (the integral of) a local effective potential $V(\phi)$, i.e.\ a simple function of the field with no derivatives. And the tropical effective potential satisfies the following partial differential equation:
\be \label{eq:Borinsky}
\left(\sum_{n\geq 2}   \left( n \f{D-2}{2} - D\right) \l_n \f{\p}{\p \l_n}  +   D  - \f{D-2}{2} \phi \f{\p}{\p\phi} \right) V(\phi)  = \left( 1 + \f{\p^2 V}{\p \phi^2 }  \right)^{-1}  -1  \;.
\ee
In the derivation of such equation there is a caveat: for any choice of bare potential there will be some choice of dimension $D=D_c$, the upper critical dimension of that interaction, at which one encounters logarithmic divergences in the bare perturbative expansion. At such value of $D$, one should regularize the theory, e.g.\ analytically continuing to $D=D_c-2\eps$, and proceed with renormalization as usual, leading to a version of \eqref{eq:Borinsky} in terms of renormalized quantities, as done by Balduf and Panzer \cite{Balduf:2025idm} for the case of a quartic potential, with $D_c=4$.

\end{enumerate}

At this stage, anyone who has ever played with the FRG would notice that equation \eqref{eq:Borinsky} has a surprising familiarity: the equation has a striking resemblance to the Wetterich equation in the local potential approximation, and for a special choice of IR cutoff, the Litim cutoff \cite{Litim:2001up,Litim:2002cf}.
This observation is particularly surprising given that equation \eqref{eq:Borinsky} was derived in \cite{Borinsky:2025stz} without any reference to the renormalization group, and with a different IR regulator.

The purpose of this paper is to make the connection between tropicalization and FRG more precise, explain it in detail, and extend it to more general IR cutoffs than the one considered in \cite{Borinsky:2025stz,Balduf:2025idm}.

In section~\ref{sec:background}, we set the notation and we review some background on long-range models, FRG and tropicalization.
In section~\ref{sec:tropicLPA}, we study the tropical limit of the LPA equation, with a simple IR cutoff $\k$ as in \eqref{eq:Sxi}, and show how it matches the results of \cite{Borinsky:2025stz,Balduf:2025idm}, thus establishing a precise relation between  different versions of the equation.
In section~\ref{sec:tropicW-genCutoff}, we show how the same tropical LPA equation is obtained from the full Wetterich equation in the tropical limit, for a more general class of cutoffs.
Lastly, we conclude in section~\ref{sec:concl} with a summary and outlook.

\section{Background}
\label{sec:background}

We denote $d$ the dimension of the Euclidean space $\mathbb{R}^d$, where as usual we set $x^2=\sum_{\m=1}^d (x^\m)^2$ for $x\in \mathbb{R}^d$ and $x^\m$ its components in a given frame.
In general, when writing simply $x$ we mean the vector in $\mathbb{R}^d$, while for expressions depending on the modulus of $x$ we will use $|x|$ or $x^2$.
We use the compact notation $\int_x=\int_{\mathbb{R}^d}\dd x$ for integrals in position space, and similarly $\int_p=\int_{\mathbb{R}^d}\f{\dd p}{(2\pi)^d}$ in momentum space.
In order to simplify the notation, we sometimes denote arguments of functions as indices, for instance $\vph(x) \equiv \vph_x$, $C(x,y) = C_{xy}$, and we introduce a trace as $\Tr[A] =\int_x A_{xx}$ and a dot product as $\vph \cdot A \cdot \vph \equiv  \int_{x,y} \; \vph_x A_{xy} \vph_y$, $J\cdot \vph=\int_x J_x \vph_x$, etc.

We construct in the standard way a Euclidean field theory for a single real scalar field $\vph:\mathbb{R}^d\to \mathbb{R}$, 
in terms of a Gaussian measure with covariance (or free propagator) $C_{xy}$, denoted $d\m_{C} [\vph] $, and an interaction part of the action functional, $S_I[\vph] = \sum_{n\geq 2} \f{\l'_n}{n!} \int_x \vph_x{}^n$.
We define the partition function with external source $J:\mathbb{R}^d\to \mathbb{R}$ as
\be \label{eq:Z}
\cZ[J] = e^{W[J]}  = \int d\m_{C} [\vph] \, e^{-S_I[\vph] +J\cdot \vph} \;.
\ee

We will assume Euclidean invariance throughout, that is, we assume that the covariance $C_{xy}$ is  translation and rotation invariant, and thus it is only a function of $|x-y|$. 

A normalized centered Gaussian measure $\diff \mu_{C}[\vph]$ with covariance $C$ can be written formally as
\be \label{eq:gauss-measure}
d\m_C [\vph] \equiv \, e^{-\frac{1}{2}\vph\cdot C^{-1}\cdot \vph} \,  \sqrt{\det (C^{-1})} \, [d\vph] \;,
\ee
with $[d\vph]$ a translation invariant measure, normalized such that $\int [d\vph] e^{-\f12  \vph\cdot\vph}=1$.

More generically, the Gaussian measure is defined by its moments, or $n$-point functions, via  the Wick theorem:
\begin{equation}\label{eq:Wickthm}
\begin{split}
  \Braket{\vph_{x_1} \dots \vph_{x_n}  } & =
  \int  \diff \mu_{C}[\vph] \;  \vph_{x_1} \dots \vph_{x_n} 
= \begin{cases}
      \sum_{P \in P_n } \prod_{\{i,j\}\in P} C_{x_i x_j} \quad  &(n \text{ even}),\\
      0 & (n \text{ odd}),   
      \end{cases} 
\end{split}
\end{equation}
where, for $n$ even, $P_n$ is the set of
pairings of $n$ elements, that is partitions of $\{1,\ldots,n\}$ into 2-element subsets.
Equivalently, the partition function for the non-interacting Gaussian theory is:
\begin{equation}\label{eq:ZJ}
    \cZ_0[J] \equiv \int \diff \mu_{C}[\vph] \; e^{J\cdot\vph} = e^{\frac{1}{2} J \cdot C \cdot J} \; .
\end{equation}

In the interacting case, the $n$-point functions are modified by the presence of the interacting action $S_I[\vph]$,
\begin{equation}   \label{eq:n-point}
\begin{split}
  \Braket{\vph_{x_1} \dots \vph_{x_n}  } & =  \frac{1}{\cZ[0]} \f{\d^n \cZ[J]}{\d J_{x_1} \dots \d J_{x_n}  }
 =\frac{1}{\cZ[0]}\int  \diff \mu_{C}[\vph] \; e^{-S_I[\vph]} \;  \vph_{x_1} \dots \vph_{x_n}  
  \; .
\end{split}
\end{equation}

In order to deal with the exponential in \eqref{eq:n-point}, the standard perturbative procedure for polynomial actions amounts to Taylor expanding it,
\be
\Braket{\vph_{x_1} \dots \vph_{x_n}  } = \frac{ \int  \diff \mu_{C}[\vph] \; \sum_{q\ge 0}\frac{1}{q!} \Big(-S_I[\vph]  \Big)^q \;\vph_{x_1} \dots \vph_{x_n} }{\int  \diff \mu_{C}[\vph] \; \sum_{q\ge 0}\frac{1}{q!} \Big(-S_I[\vph]  \Big)^q}\;,
\ee
and then commuting the Taylor sum with the Gaussian integral. Computing the latter term by term using the Wick theorem in Eq.~\eqref{eq:Wickthm}, we obtain the perturbative Feynman series:\footnote{Perturbation theory naturally leads to the introduction of different families of combinatorial objects associated to abstract graphs, in particular with the possibility of carrying or not labels and an embedding in a two-dimensional surface. A recent review of such combinatorial aspects for the case of a generic interaction can be found in \cite{Benedetti:2026uwq}. Here, we stick to unlabelled non-embedded graphs for an easier comparison to the literature on the tropical limit.}
\be \label{eq:Feynman-x}
\Braket{\vph_{x_1} \dots \vph_{x_n}  } = \sum_{G\in\cG_n} \frac{\prod_{v\in V_G}(-\l'_{|v|})}{|\text{Aut}(G)|} \int \prod_{i\in V_G} \dd x_i \prod_{\{i,j\}\in E_G} C_{x_i x_j} \;,
\ee
where $\cG_n$ is the set of unlabelled graphs with $n$ external (univalent) vertices, each connected component containing at least one of them.\footnote{That is, no vacuum graphs appear in the expansion. This is a consequence of having divided by $\cZ[0]$ in the definition of the $n$-point function.} For each graph $G\in\cG_n$, we have also denoted $E_G$ and  $V_G$ the sets of edges and internal vertices, respectively, $\text{Aut}(G)$ the automorphism group of $G$, and $|v|$ the degree of a vertex $v\in V_G$.

The perturbative series suffers from several types of divergences:
\begin{itemize}
\item UV divergences, due to the behavior of $C_{xy}$ at $x\sim y$;
\item IR divergences, due to a slow fall-off of $C_{xy}$ for $|x-y|\to\infty$ in massless theories;
\item vanishing radius of convergence of the series, due to the singularity of the integral for the wrong sign of the couplings, corresponding to a branch cut in the complex plane of the couplings.
\end{itemize}

The last point is at the heart of many studies on large-order behavior of perturbation theory, Borel summability and resurgence (e.g.\ \cite{LeGuillou:1990pt,Aniceto:2018bis}), and it is also one motivation for tropicalization, as the latter allows the perturbative computations to be pushed to very high orders \cite{Borinsky:2020rqs,Balduf:2023ilc,Moult:2026jol}.
However, we will not be concerned with it here.

The UV and IR divergences can instead be tamed by introducing a regularized covariance with UV and IR cutoffs. 
Studying the cutoff-dependence of the QFT is then the subject of the renormalization group.
In the following subsection we will make a specific choice of covariance and type of interaction, and in the next two subsections we will introduce explicit regularizations and review how they lead to FRG and tropicalization, respectively.

\paragraph{Effective action.}
We have recalled that the full $n$-point functions are generated by $\cZ[J]$ as in \eqref{eq:n-point}. 
The connected correlators are instead generated by $W[J]$, defined in \eqref{eq:Z}.
Before moving on, we also introduce the effective action via a Legendre transform:
\be \label{eq:barGamma}
\bar{\G}[\phi]  =  J[\phi]\cdot\phi - W[J[\phi]] \; ,
\ee
where $J[\phi]$ solves the equation extremizing the right-hand side:
\be
\f{\d W}{\d J_x} = \phi_x \; .
\ee
This definition implies
\be
 \f{\d^2W}{\d J_{x_1} \d J_{x_2}}  = \left( \f{\d^2 \bar{\G}}{\d \phi \d \phi}  \right)^{-1}_{x_1 x_2} \;,
\ee
where the left-hand side is evaluated at  $J[\phi]$, and the inverse on the right-hand side is in the sense of integral kernels.
Lastly, for convenience, one defines the interacting part of the effective action,
\be \label{eq:Gamma}
\G[\phi]  =  \bar{\G}[\phi]  - \f12 \phi \cdot C^{-1}\cdot \phi \; .
\ee

Expanding the effective action in powers of the field, and using translation invariance, we write:
\be \label{eq:vertex-expansion}
\begin{split}
\Gamma[\phi] & = \sum_{n\geq 0} \frac{1}{n!} \int_{x_1,\ldots, x_n} \Gamma^{(n)}(x_1,\ldots,x_n) \phi_{x_1} \cdots \phi_{x_n}\\
&= \sum_{n\geq 0} \frac{(2\pi)^d}{n!} \int_{p_1,\ldots, p_n} \hat\Gamma^{(n)}(p_1,\ldots,p_n) \hat\phi_{p_1} \cdots \hat\phi_{p_n} \delta\left(\sum_{i=1}^n p_i \right) \;.
\end{split}
\ee
In perturbation theory, each vertex function (or \emph{proper vertex}) $\Gamma^{(n)}$ is given by an expansion as in \eqref{eq:Feynman-x}, up to an overall sign, but with $G\in\mathcal{G}_n^{\text{1PI}}$, the latter being the set of one-particle irreducible (1PI) graphs with $n$ amputated external legs.
In momentum space, translation invariance implies the relation
\be
\begin{split}
\hat\Gamma^{(n)}(p_1,\ldots,p_n) (2\pi)^d \delta\left(\sum_{i=1}^n p_i \right) &= \int_{x_1,\ldots,x_{n}} e^{\im \sum_{j=1}^{n} p_j x_j} \,\Gamma^{(n)}(x_1,\ldots,x_{n}) \\
&= \int_{x_n} e^{\im x_n \sum_{j=1}^{n} p_j } \int_{x_1,\ldots,x_{n-1}} e^{\im \sum_{j=1}^{n-1} p_j x_j} \,\Gamma^{(n)}(x_1,\ldots,x_{n-1},0) \;,
\end{split}
\ee
and therefore the reduced proper vertices $\hat\Gamma^{(n)}$ can be written as
\be \label{eq:redVertices}
\begin{split}
\hat\Gamma^{(n)}(p_1,\ldots,p_{n-1},-\sum_{j=1}^{n-1} p_j ) &= \int_{p_n} \hat\Gamma^{(n)}(p_1,\ldots,p_n) (2\pi)^d \delta\left(\sum_{i=1}^n p_i \right) \\
&= \int_{x_1,\ldots,x_{n-1}} e^{\im \sum_{j=1}^{n-1} p_j x_j} \,\Gamma^{(n)}(x_1,\ldots,x_{n-1},0) 
\;.
\end{split}
\ee
Notice that the latter clearly depends on $n-1$ momenta, but the choice of which ones to retain is arbitrary, hence one usually writes $\hat\Gamma^{(n)}(p_1,\ldots,p_n)$, with the implicit assumption that the reduced proper vertex is defined on the momentum-conserving subspace. Moreover, in perturbation theory, one often computes $\hat\Gamma^{(n)}$ as a sum of 1PI diagrams with $n$ external legs, allowing arbitrary external momenta, that is, defining an extension of the reduced proper vertex away from the momentum-conserving subspace. However, any such extension is not unique, as one could add to $\hat\Gamma^{(n)}$ a term that vanishes on the momentum-conserving subspace. This is why the most natural definition of $\hat\Gamma^{(n)}$ as Fourier transform of $\Gamma^{(n)}$ is the one above, defined on the momentum-conserving subspace.

\subsection{Long-range scalar field theory}
\label{sec:LR}

For our target theory (i.e.\ the formal theory without regulators) we will choose as free covariance  the inverse of a fractional Laplacian, which in momentum space is simply
\be \label{eq:C-LR}
\hat{C}(p) =  (p^2)^{-\xi} \;, \qquad 0<\xi<1 \;,
\ee
while in position space it reads
\be \label{eq:freeC}
C(x,y) = \frac{c(\D_\phi)}{|x-y|^{2\D_\phi}} \;, \qquad c(\D_\phi)=\frac{\Gamma(\D_\phi)}{2^{d-2\D_\phi}\pi^{d/2}\Gamma(\frac{d}{2}-\D_\phi)} \;, 
\ee
with $\D_\phi=d/2-\xi$ being the scaling dimension of the field $\vph$. 

In the noninteracting case, such a choice of covariance defines a generalized free field theory (also known as fractional Gaussian field \cite{Lodhia:2016fractional}), while the $\xi=1$ case defines the standard free field theory.

In the interacting case, models with such choice of Gaussian part are known as long-range models, because the Gaussian part  of the action contains the inverse covariance (see \eqref{eq:gauss-measure}), and for $\xi<1$ this corresponds to a nonlocal kernel (obtained from \eqref{eq:freeC} by taking $\xi\to-\xi$, or $\D_\phi\to d- \D_\phi$) that represents a continuous version of the kernel appearing in statistical lattice models with long-range interactions.
A peculiarity of these models is that the fundamental field $\vph$ has no anomalous dimension, i.e.\ its scaling dimension $\D_\phi$ ``sticks" to its canonical value defined above \cite{Fisher:1972zz,Lohmann:2017,Benedetti:2020rrq,Benedetti:2024mqx}.

As a concrete example of interacting long-range model, let us consider a quartic potential:
\be
S_I[\vph] = \int_x \left( \f{\l'_2}{2} \vph(x)^2 + \f{\l'_4}{4!} \vph(x)^4 \right) \;.
\ee
When $\xi=d/4$, the $\vph^4$ operator is marginal, i.e.\ it has canonical scaling dimension $\D_{\vph^4}=d$. Therefore, in this case we have a just-renormalizable theory. For later reference, it is also useful to recall how this follows from a standard computation of the superficial degree of divergence $\bar{\omega}(G)$ of a graph $G\in\cG_n$, which is defined as the scaling exponent in $t$ of the Feynman integral of $G$ under a global rescaling by a factor $t$ of all the momenta:
\be
\bar{\omega}(G) = d L(G) - 2\xi |E_G| = d- n \D_\phi + (d-4\xi)  |V_G| \;,
\ee
where $|E_G|$ and $|V_G|$ are the number of edges and vertices of $G$, respectively, $L(G)\equiv  |E_G| -  |V_G|+ 1$ is the cyclomatic number, counting the number of loops, and we used $2 |E_G| = 4 |V_G|-n$.
In other words, $\bar{\omega}(G)$ gives an estimate of how divergent is the Feynman integral of $G$ when all momenta become large. 
Therefore, for $d-4\xi>0$ any $n$-point function will behave worse and worse as we increase the perturbative order (i.e.\ the number of vertices), hence the theory is non-renormalizable, while  for $d-4\xi<0$ we have the opposite situation and only a small number of diagrams has overall UV divergences, hence the theory is super-renormalizable. In the marginal case $d-4\xi=0$, we have overall UV divergences only for $n\leq 4$, but at all perturbative orders.

In RG studies we are interested in the IR behavior and its implications for phase transitions. Therefore, in RG parlance, we say that the quartic interaction is irrelevant for $\xi\in(0,d/4)$, thus leading to mean field exponents for the phase transition \cite{Aizenman:1988}, and relevant for $\xi>d/4$, thus leading to nontrivial exponents that have been computed up to eight loops in perturbation theory near the mean field end \cite{Fisher:1972zz,Benedetti:2020rrq,Benedetti:2024mqx,Behan:2023ile,Rong:2024vxo,Zheng:2026eti}.
The critical case is $\xi=d/4$, which as usual for scalar theories gives marginally irrelevant behavior, i.e.\ triviality.
As $\xi$ is increased above the critical case, at some value $\xi=\xi^*\in(d/4,1)$ a crossover takes place, leading to the short range universality class \cite{Sak:1973,Brezin:2014,Behan:2017dwr,Behan:2017emf,Benedetti:2024wgx,Benedetti:2025nzp}. See also \cite{Behan:2025ydd} for a generalization to higher-order interactions.

\subsection{Functional renormalization group}
\label{sec:FRG}

In order to regularize the divergences that would appear in the perturbative expansion, the covariance $C$ is assumed to depend on a UV cutoff $\L$ and an IR cutoff scale $\k$, both of mass dimension one and with $\L>\k>0$, so that the perturbative expansion of the partition function is well defined. 
The FRG consists in deriving exact flow equations with respect to $\k$ for the functionals $\cZ[J]$, $W[J]$ or $\G[\phi]$, and then studying them by means of various approximations schemes.

For long-range models, we might write the regularized version of \eqref{eq:C-LR} as
\be \label{eq:C_K}
\hat{C}(p) = \f{K(p^2/\k^2,p^2/\L^2;\xi)}{(p^2)^{\xi} } \;,
\ee
for some dimensionless cutoff function $K(x,y;\xi)\geq 0$ satisfying appropriate conditions guaranteeing the implementation of cutoffs. In particular, one imposes an IR regularization condition,\footnote{The normalization of $f(0)$ could of course be any positive constant, but this can be absorbed into a redefinition of $\k$, hence we fix it to one.}
 \be
 \lim_{ p\to 0  }  \left(\f{\k^2}{p^2}\right)^{\xi} K(p^2/\k^2,p^2/\L^2;\xi) = f(\k/\L;\xi) > 0\;, \quad f(0;\xi)=1 \;,
 \ee
for some arbitrary positive and non-singular function $f(x;\xi)$, and a UV regularization condition, typically such as 
\be
 \lim_{p\to \infty}  \left(\f{p^2}{\L^2}\right)^{\g} K(p^2/\k^2,p^2/\L^2;\xi) = 0 \;, \quad \forall \g\in\mathbb{R}\;.
\ee
Moreover, we should recover \eqref{eq:C-LR} when removing the cutoffs, hence we demand
\be
\lim_{ \substack{\k\to 0 \\ \L\to \infty} } K(p^2/\k^2,p^2/\L^2;\xi) = 1 \;.
\ee
Lastly, for a neat interpretation of the RG procedure in terms of separation of high and low modes one could require \cite{ZinnJustin:2002ru,Morris:1993qb}  that the cutoff function satisfies the additivity property $K(x,z;\xi)=K(x,y;\xi)+K(y,z;\xi)$ for $x>y>z$, or at least that it satisfies $K(x,x;\xi)=0$, such that $\lim_{\k\to\L}\hat{C}(p) = 0$. However, this is not needed for the derivation of the Polchinski or Wetterich equations, so we do not impose such property.\footnote{However, we should keep in mind that without such properties, the relation between the bare theory and the initial condition for the flow becomes highly nontrivial.}

Taking the $\k \f{d}{d \k}$ derivative of the partition function \eqref{eq:Z}, and using the formal definition \eqref{eq:gauss-measure} for the Gaussian measure, we find:
\be
\begin{split}
\k \f{d}{d \k}\cZ[J] &= \int d\m_{C} [\vph] \, e^{-S_I[\vph] +J\cdot \vph} \left(-\frac{1}{2}\vph\cdot \k \f{d}{d \k} C^{-1}\cdot \vph +\f12 \Tr[C\cdot \k \f{d}{d \k} C^{-1}]  \right) \\
\\
&= -\frac{1}{2} \left( \f{\d}{\d J}\cdot \k \f{d}{d \k} C^{-1}\cdot  \f{\d}{\d J} -  \Tr[C\cdot \k \f{d}{d \k} C^{-1}]  \right) \cZ[J] \;,
\end{split}
\ee
with the second term clearly coming from the normalization of the measure.

In terms of the generator of connected correlators $W[J]$, this becomes the Polchinski equation,
\be
\k \f{d}{d \k} W[J] =  -\frac{1}{2}\f{\d W}{\d J}\cdot \k \f{d}{d \k} C^{-1}\cdot  \f{\d W}{\d J}  -\frac{1}{2} \Tr\left[\k \f{d}{d \k} C^{-1}\cdot \left( \f{\d^2W}{\d J \d J} -C \right) \right] \;,
\ee
where we used
\be
\f{\d^2 \cZ}{\d J_{x_1} \d J_{x_2}} =  \left( \f{\d^2W}{\d J_{x_1} \d J_{x_2}} + \f{\d W}{\d J_{x_1}} \f{\d W}{\d J_{x_2}} \right) e^W \;.
\ee

Lastly, we can switch to a flow equation for the 1PI effective action, using the definitions and properties \eqref{eq:barGamma}-\eqref{eq:Gamma}. We find
\be \label{eq:Wetterich}
\begin{split}
\k \f{d}{d \k} \G[\phi]  &= \f12   \Tr\left[\k \f{d}{d \k} C^{-1}\cdot \left( \left( C^{-1} + \f{\d^2 \G}{\d \phi \d \phi}  \right)^{-1}  -C \right) \right] 
\;,
\end{split}
\ee
also known as the Wetterich equation \cite{Wetterich:1992yh,Morris:1993qb}.\footnote{Typically, in the FRG literature the vacuum (i.e.\ field independent) term on the right-hand side is omitted, and the inverse covariance is traded for the IR cutoff $R_{\k}(p) = \hat{C}(p)^{-1} - \hat{C}(p)^{-1}_{|_{\k=0}}$, absorbing the unregularized kinetic term into the definition of $\G[\phi]$. We depart from such traditional choices, because we find that our conventions are more convenient in the context of long-range models and tropicalization.}

\paragraph{Dimensionless variables.}

Introducing dimensionless variables
\be
\begin{split}
& \tilde\phi(\tilde{x}) = \k^{-\D_{\phi}}\, \phi(\tilde{x}/\k) \;, \quad   \hat{\tilde\phi}(\tilde{p}) = \k^{d-\D_{\phi}}\, \hat\phi(\k \tilde{p}) \;, \\
& \tilde{C}(\tilde{x}) = \k^{-2\D_{\phi}} C(\tilde{x}/\k) \;, \quad \tilde{C}^{-1}(\tilde{x}) = \k^{-2(d-\D_{\phi})} C^{-1}(\tilde{x}/\k) \;, \\
& \hat{\tilde{C}}(\tilde{p})= \k^{d-2\D_{\phi}} C( \k \tilde{p}) \;,
\end{split}
\ee
the Wetterich equation transforms to
\be \label{eq:dimlessWetterich}
\left(\k \f{\p}{\p \k}{\Big|_{\tilde{\phi}}} -(\D_{\phi} + \tilde{x} \p_{\tilde{x}} ) \tilde{\phi}\cdot \f{\d}{\d\tilde{\phi}} \right)\tilde{\G}[\tilde{\phi}] = \f12   \Tr\left[\k \f{d}{d \k} {C}^{-1}\cdot \left( \left( {C}^{-1} + \f{\d^2 \G}{\d  \phi \d  \phi}  \right)^{-1}  -{C} \right) \right] \;,
\ee
where $\f{\p}{\p \k}{\Big|_{\tilde{\phi}}} $ means that the derivative does not act on the dimensionless variable $\tilde\phi$, and for compactness we have transformed to dimensionless variables only the left-hand side.
After some massaging of the dilation operator $x \p_x$, one obtains:
\be \label{eq:dimlessWetterich_p}
\left(\k \f{\p}{\p \k}{\Big|_{\tilde{\phi}}} -\D_{\phi} \,\tilde{\phi}\cdot \f{\d}{\d\tilde{\phi}} +  d - \cL_{\p}\right)\tilde{\G}[\tilde{\phi}] = \f12   \Tr\left[\k \f{d}{d \k} {C}^{-1}\cdot \left( \left( {C}^{-1} + \f{\d^2 \G}{\d  \phi \d  \phi}  \right)^{-1}  -{C} \right) \right] \;,
\ee
where $\cL_{\p}=d+\hat\phi\cdot p\p_p\f{\d}{\d\hat\phi}$ is an operator that counts the number of powers of momenta in each
vertex $\hat\Gamma^{(n)}$ \cite{Morris:1994ie} (see also \cite{Bagnuls:2000ae,Rosten:2010vm}), or rather in each term in the derivative expansion of the vertex.

\paragraph{Derivative expansion and local potential approximation.}

The derivative expansion of the effective action is:\footnote{Notice that for short-range theories, denoting $Z_k$ the usual wave-function renormalization, we would identify $Z(0)=Z_k-1$, rather than $Z(0)=Z_k$, because in the definition of $\G[\phi]$ we have subtracted the full kinetic term.}
\be \label{eq:der-exp}
\G[\phi]  =  \int \dd x\left( V(\phi) + \f12 (\p_\m\phi)^2 Z(\phi) + O(\p^4) \right) \;.
\ee
In general, the equations for $V(\phi)$, $Z(\phi)$, etc., do not close at a given order, as for example the equation for $V(\phi)$ depends on terms in $\G[\phi]$ of arbitrary order in derivatives as long as they are quadratic in the field.\footnote{A more limited hierarchy of equations is obtained in the field expansion, i.e.\ for the proper vertices $\G^{(n)}$, in the sense that the flow equation for  $\G^{(n)}$ depends at most on  $\G^{(m)}$ with $m\leq n+2$ \cite{Morris:1993qb}.}

In the local potential approximation (LPA) one keeps only the first term, i.e.\ the effective potential $V(\phi)$, whose flow equation can then be obtained from the Wetterich equation evaluated at a constant field configuration.
Therefore, the full functional differential equation becomes a nonlinear parabolic partial differential equation for the effective potential:
\be \label{eq:LPA}
\begin{split}
\left(\k \f{\p}{\p\k} +  d  - \D_{\phi}  \tilde{\phi} \f{\p}{\p\tilde{\phi}} \right) \tilde{V}(\tilde{\phi}) & = \f{1}{2 \k^d} \widetilde\Tr\left[\k \f{d}{d \k} {C}^{-1}\cdot \left( \left( {C}^{-1} + \f{\p^2 {V}}{\p \phi^2 }  \right)^{-1}  -{C} \right) \right] \\
& = \f12  \int_p   \left( \left( \hat{\tilde{C}}^{-1}(p) + \f{\p^2 \tilde{V}}{\p \tilde\phi^2 }  \right)^{-1}  -\hat{\tilde{C}}(p) \right) \left(d-2\D_\phi - 2 p^2 \f{\p}{\p p^2} \right) \hat{\tilde{C}}(p)^{-1} 
\;,
\end{split}
\ee
where we introduced the dimensionless potential $\tilde{V}(\tilde{\phi})=\k^{-d} \, V(\k^{\D_{\phi}} \tilde{\phi})$, and the volume-normalized trace $\widetilde\Tr[A]=\lim_{L\to\infty}\int_{[-L,L]^d} \dd x\, A_{xx} /\text{Vol}(L)$, with $\text{Vol}(L)= \int_{[-L,L]^d} \dd x\,1$, such that for a translation-invariant kernel $A_{xy}$ depending only on the difference $x-y$, we have $\widetilde\Tr[A]=A_{xx}=A_{00}$.

We stress that although the LPA equation is a closed equation for $V(\phi)$, in general it cannot be exact, because the flow equations for terms containing derivatives will be non-vanishing due to their dependence on the potential. For example, projecting the Wetterich equation on $\k\p_\k Z(\phi)$ one finds a term proportional to $(V''')^2$ (e.g.\ \cite{Defenu:2017dec}), and thus the condition $Z(\phi)=0$ is not preserved by the flow.

\paragraph{Cutoff choice.}
The presence of the multiplicative factor $\f{d}{d \k} C^{-1}$ on the right-hand side of the Wetterich equation has an important practical consequence that is widely exploited in the FRG literature: 
for a very large class of IR regularizations, i.e.\ those for which $\f{d}{d \k} C^{-1}$ decays sufficiently fast at large momenta, the functional trace remains finite even when removing the UV cutoff, that is, in the limit  $\L\to\infty$.
Therefore, it is customary to only introduce the IR cutoff $\k$ and forget about the UV problems of the path integral.\footnote{This leads again to difficulties in interpreting the initial conditions of the flow, but this is not a problem if we are only interested in checking the existence of fixed points and studying their properties.}

A very common choice of IR cutoff is the so-called Litim cutoff \cite{Litim:2001up}, that, adapted to the long-range case as in \cite{Defenu:2014bea}, reads
\be \label{eq:Litim}
\hat{C}(p)^{-1} = (p^2)^{\xi} + (\k^{2\xi} - (p^2)^{\xi} ) \theta( \k^{2} - p^2) \;,
\ee
and leads to the LPA equation
\be \label{eq:LPA-Litim}
\left(\k \f{\p}{\p\k} +  d  - \D_{\phi}  \tilde{\phi} \f{\p}{\p\tilde{\phi}} \right) \tilde{V}(\tilde{\phi})  = \left( 1 + \f{\p^2 \tilde{V}}{\p \tilde\phi^2 }  \right)^{-1}  -1  \;,
\ee
up to a multiplicative constant on the right-hand side, that can be set to one by a simultaneous rescaling of potential and field (e.g.\ \cite{Benedetti:2026tpa}).

\subsection{Tropicalized quantum field theory}
\label{sec:TQFT}

Following \cite{Borinsky:2025stz}, the tropical limit corresponds to taking the limits $\xi\to 0$ and $d\to 0$ simultaneously in a long-range model, while keeping the ratio $d/\xi\equiv D$ finite. 
As a crucial ingredient, a mass-like IR regulator is introduced in the free covariance:
\be \label{eq:C}
\hat{C}(p) =  \f{1}{(p^2+\k^2)^{\xi}} \;, \qquad \k>0\;.
\ee
It should be noted that due to the long-range nature of the model, the parameter $\k$ does not correspond to a standard mass term, by which we would rather mean a local $\vph^2$ operator in the action. Indeed the latter is associated to a relevant parameter that should be tuned in order to reach criticality, and thus it is related to the deviation from the critical temperature of the underlying statistical model.
The deformation \eqref{eq:C} is instead nonlocal, and it has no obvious physical interpretation other than that of an IR regularization, but it has a number of technical advantages with respect to a physical mass term, as explained in  \cite{Benedetti:2020rrq}:  in particular, the propagator \eqref{eq:C} is analytic at $p^2=0$, and it admits useful transformations, such as  a K\"all\'en--Lehmann representation or a Schwinger parametrization. The latter reads
\be\label{eq:param}
 \hat{C}(p) =  \frac{1}{\Gamma(\xi)} \int_0^{\infty} d \a \;\a^{\xi -1 } e^{- \a p^2 -\a \k^2} \;,
\ee
and it is used as a first step in the derivation of the parametric representation of the generic Feynman integral given below.

No explicit UV regularization was chosen in \cite{Borinsky:2025stz}, but an analytic continuation in $D$ might be needed, as evidenced in \cite{Balduf:2025idm}.

One starts from the perturbative expansion \eqref{eq:Feynman-x} for the long-range model, which we rewrite explicitly in momentum space for the case of the reduced proper vertices defined in \eqref{eq:vertex-expansion}:
\be \label{eq:Gamma-n-pert}
\hat\Gamma^{(n)}(p_1,\ldots,p_n)=- \sum_{G\in\mathcal{G}_n^{\text{1PI}}}\frac{\prod_{v\in V_G}(-\k^{\xi(|v|-(|v|-2)D/2)}\lambda_{|v|})}{|\text{Aut(G)}|} \, I_{G}^\xi(p_1,\ldots,p_n) \;,
\ee
where $\mathcal{G}_n^{\text{1PI}}$ is the set of 1PI unlabelled graphs with $n$ amputated external legs, and we have introduced the dimensionless couplings $\l_n = \k^{n\D_\phi-d} \l'_n = \k^{\xi(n(\f{D}{2}-1)-D)} \l'_n$,
and the Feynman integral $I_{G}^\xi(p_1,\ldots,p_n)$.\footnote{Notice that in \eqref{eq:vertex-expansion} we have already pulled out a normalized delta function, so our $I_{G}^\xi(p_1,\ldots,p_n)$ coincides with Borinsky's $\tilde{I}_{G,\kappa}^\xi(p_1,\ldots,p_n)$, but we omit the tilde.}
Written in Feynman parametrization, the latter reads
\be \label{eq:I_G}
I_{G}^\xi(p_1,\ldots,p_n) =
\begin{cases}
1 \;, & \text{if } L(G)=0 \;, \\
\frac{\xi\cdot\Gamma(\omega_D(G)\,\xi)}{(\xi\cdot\Gamma(\xi))^{|E_G|}(4\pi)^{L(G) D \xi/2}} \int_{\mathbb{P}^{E_G}_{>0}}\left(\frac{\prod_{e\in E_G} \, y_e^{1/\xi}}{\mathcal{U}(y^{1/\xi})^{D/2-\omega_D(G)}\,\mathcal{F}(y^{1/\xi})^{\omega_D(G)}}\right)^\xi\,\Omega[y] \;, & \text{if } L(G)\geq 1 \;,
\end{cases}
\ee
where we introduced, as in \cite{Borinsky:2025stz},  a rescaled definition of the superficial degree of divergence
\be
\omega_D(G) = - \f{1}{2\xi} \bar{\omega}(G) = |E_G| - \f{D}{2} L(G) \;,
\ee
the positive part of the real projective space 
\be
\mathbb P_{>0}^{E_G}=\left\{y\in\mathbb{R}^{|E_G|} \,:\,y_e\sim t y_e\,\text{and}\,\text\,y_e>0,\;\text{for}\; t>0\;\text{and}\;e=1,\ldots,|E_G|\right\} \;,
\ee
with its canonical volume form\footnote{See also \cite{Weinzierl:2022eaz} for more details on the projective nature of the integral and the associated ``gauge" choices. The standard choice is to write $\int_{\mathbb{P}^{E_G}_{>0}} \Omega[y]  = \int_{y_e\geq 0} \prod_e \f{dy_e}{y_e} \d(1-\sum_e y_e)$. Other possible choices are obtained by restricting the sum inside the Dirac delta to a subset of the edges (Cheng-Wu theorem) \cite{Weinzierl:2022eaz}.} 
\begin{equation}
    \Omega[y]=\sum_{e=1}^{|E_G|}(-1)^{|E_G|-e}d\log y_1 \;\wedge\dots\wedge\;\widehat{d\log\,y_e}\;\wedge\dots\wedge \;d\log y_{|E_G|} \;,
\end{equation}
where the hat indicates that the corresponding term is omitted. Lastly, we introduced also the first and second Symanzik polynomials,
\be
\mathcal U_G(\alpha)
=
\sum_{T \subset G}
\prod_{e\notin T}\alpha_e \;,
\ee
and
\be
\mathcal F_G(\alpha)
=
\sum_{F \subset G}
p(F)^2 \prod_{e\notin F}\alpha_e
+\k^2\,\mathcal{U}_G(\alpha)\,\sum_{e \in E_G}\alpha_e \;,
\ee
respectively. Here, the sums are over all spanning trees $T$ and all spanning 2-forests $F$ of $G$, and $p(F)$
is the total momentum flowing between the two components of  $F$.

The derivation of \eqref{eq:I_G} is rather standard, see for example \cite{Bogner:2010kv,Weinzierl:2022eaz}, except for an explicit use of the double-scaling relation $d=\xi D$ and a redefinition of the Feynman parameters as $\a_e=x_e^{1/\xi}$.
The change of variables is introduced in view of the $\xi\to 0$ limit, which for $L(G)\geq 1$ gives
\be \label{eq:trop-I_G}
\lim_{\xi\to 0} I_{G}^\xi(p_1,\ldots,p_n) = 
\frac{1}{\omega_D(G)} \int_{\mathbb{P}^{E_G}_{>0}} \frac{\prod_{e\in E_G} \, x_e}{\cU_G^{\rm tr}(x)^{D/2-\omega_D(G)}\,\cF_G^{\rm tr}(x)^{\omega_D(G)}}\,\Omega \equiv  I_{G}^{{\rm tr},n} \;,
\ee
where the superscript ``tr" on the Symanzik polynomials stands for the tropical approximation of the given polynomial, defined as follows.
For a polynomial $p(\bm x)=\sum_{\bm k\in I}a_{\bm k}\prod_{i=1}^{n}x_i^{k_i}$, where $\bm{k}=(k_1,\ldots,k_n)$ is an $n$-tuple running over a finite set of multi-indices $I$, and where $a_{\bm k}> 0\quad\text{for all }\bm{k}\in I$, the tropical approximation of $p$ is given  by\footnote{
This definition is not the standard definition of tropical polynomial that one might encounter in tropical geometry (e.g.\ \cite{MaclaganSturmfels2015}). Depending on the convention, tropical geometry uses either the max-plus or the min-plus semiring, which define isomorphic algebras. In the max-plus convention, tropical addition is
\[
a\oplus b=\max(a,b) \;,
\]
and tropical multiplication is
\[
a\odot b=a+b \;.
\]
Moreover, when considering the polynomial ring over a field $K$ ($=\mathbb{R}$ for real polynomials), one introduces also the \emph{valuation} map $val:K\to \mathbb{R}\cup\{-\infty\}$, satisfying appropriate axioms \cite{MaclaganSturmfels2015}.
Therefore, a tropical polynomial in this setup would be 
\[
p_{\mathrm{max}+}^{\mathrm{tr}}(\bm x) = \max_{\bm k\in I} \{ val(a_{\bm k}) + \sum_{i=1}^{n} k_i x_i  \} \;,
\]
which is a piecewise linear function from $\mathbb{R}^n$ to $\mathbb{R}$.
This standard definition is related to the definition \eqref{eq:tropPoly} by choosing $val(a)=0$ for all $a\neq 0$ and setting
\[
p_{\mathrm{max}+}^{\mathrm{tr}}(\bm x) = \ln p^{\mathrm{tr}}(e^{x_1},\ldots,e^{x_n}) \;.
\]
}
\begin{equation} \label{eq:tropPoly}
p^{\mathrm{tr}}(\bm x)
:=
\max_{\bm k\in I}
\prod_{i=1}^{n}x_i^{k_i} \;.
\end{equation}
It is straightforward to see that\footnote{For a spelled-out proof, write $p(\bm x)=p^{\mathrm{tr}}(\bmx) \sum_{\bm k\in I}a_{\bm k}(\prod_{i=1}^{n}x_i^{k_i})/p^{\mathrm{tr}}(\bmx)$. Then it follows that 
$$p^{\mathrm{tr}}(\bmx) a_{\bm{k}_{\rm max}(\bm x)}^{\xi}\leq \left( p(\bm x^{1/\xi}) \right)^{\xi} \leq  p^{\mathrm{tr}}(\bmx) (\sum_{\bm k\in I}a_{\bm k})^{\xi}\;.$$
Hence $\left( p(\bm x^{1/\xi}) \right)^{\xi} \to p^{\mathrm{tr}}(\bmx)$ for every $\bmx$. }
\be
\lim_{\xi \to 0} \left( p(\bm x^{1/\xi}) \right)^{\xi} = p^{\mathrm{tr}}(\bm x) \;,
\ee
and therefore that  \eqref{eq:trop-I_G} holds.

Crucially, since the momentum dependence of the Feynman integral is entirely contained in the coefficients of the second Symanzik polynomial, and since these are set to one by the tropical limit, the tropical amplitude $I_{G}^{{\rm tr},n}$  is independent of $p$.
Therefore, the proper vertices are also $p$-independent,
\be \label{eq:trop-Gamma-n}
\lim_{\xi \to 0}  \hat\Gamma^{(n)}(p_1,\ldots,p_n)= - \sum_{G\in\mathcal{G}_n^{\text{1PI}}}\frac{\prod_{v\in V_G}(-\k^{\xi(|v|-(|v|-2)D/2)}\lambda_{|v|})}{|\text{Aut(G)}|} \,I_{G}^{{\rm tr},n} \equiv  \hat\Gamma^{(n)}_{{\rm tr}}\;,
\ee
and therefore the full effective action reduces to an effective potential:
\be
\begin{split}
\Gamma^{\rm tr}[\phi] 
&= \sum_{n\geq 0} \frac{(2\pi)^d}{n!} \hat\Gamma^{(n)}_{{\rm tr}} \int_{p_1,\ldots, p_n}  \hat\phi(p_1) \cdots \hat\phi(p_n) \delta\left(\sum_{i=1}^n p_i \right) \\
& = \sum_{n\geq 0} \frac{1}{n!} \hat\Gamma^{(n)}_{{\rm tr}}  \int_{p_1,\ldots, p_n}  \hat\phi(p_1) \cdots \hat\phi(p_n) \int_x e^{\im x\sum_{i=1}^n p_i } \\
& = \sum_{n\geq 0} \frac{1}{n!} \hat\Gamma^{(n)}_{{\rm tr}}  \int_x \phi(x)^n \equiv \int_x V(\phi)\;.
\end{split}
\ee

In \cite{Borinsky:2025stz}, Borinsky goes on to show that the tropical potential $V(\phi)$ satisfies the partial differential equation \eqref{eq:Borinsky}.
Rather than repeating here the original derivation, we will prove such statement below from the FRG framework.

\section{Tropicalization of the LPA}
\label{sec:tropicLPA}

In this section we will study the tropical limit of the LPA equation \eqref{eq:LPA}, with the same IR regularization as in \cite{Borinsky:2025stz}, and its relation to equation \eqref{eq:Borinsky} or its renormalized version \cite{Balduf:2025idm}.

As in \cite{Borinsky:2025stz,Balduf:2025idm},  as well as in previous perturbative studies of long-range models \cite{Benedetti:2020rrq}, we choose a simple IR regularization in the form \eqref{eq:C},
and set $d = D \xi$, so that $\D_{\phi}= \xi \f{D-2}{2}$.

The choice of a simple IR regulator as in \eqref{eq:C} in the FRG has a well-known drawback:
if the derivative $\k \f{d}{d \k} \hat{C}(p)^{-1}$ does not fall off sufficiently fast for $p\to\infty$, as discussed  at the end of Sec.~\ref{sec:FRG}, then in general we cannot avoid introducing a UV cutoff in the Wetterich equation.\footnote{See also \cite{Floerchinger:2026iww} for a recent discussion of this issue.}
This problem would apply in particular to the IR regularization in \eqref{eq:C}, because we have
\be \label{eq:dCinv}
\k \f{d}{d \k} \hat{C}(p)^{-1} = 2 \xi \k^2 (p^2+\k^2)^{\xi-1} \;,
\ee
which for $\xi=1$ is a constant, and for $\xi<1$ decays only as a mild power.
However, it turns out that in the tropical limit such power decay is sufficient to provide a convergent result in the LPA.
Indeed, as clarified in the proof of the following theorem, we obtain a finite result for any $d = D \xi<2$, which is certainly satisfied in the $\xi\to 0$ limit at finite $D$.

\begin{theorem}[Tropical LPA equation]\label{th:tropLPA}
Given the IR-regulated covariance  \eqref{eq:C}, and defining $\m=\k^\xi$, in the tropical limit $\xi\to 0$ at $d/\xi\equiv D$ finite, the LPA equation  \eqref{eq:LPA} reduces to
\be \label{eq:tropicLPA}
  \left( \m \f{\p}{\p\m} + D  - \f{D-2}{2} \tilde{\phi} \f{\p}{\p\tilde{\phi}} \right) \tilde{V}(\tilde{\phi})  =   \left( 1 + \f{\p^2 \tilde{V}}{\p \tilde{\phi}^2 }  \right)^{-1}  -1  \;.
\ee
\end{theorem}

\begin{proof}
As we are interested in the $\xi\to 0$ limit at fixed $D$, we can assume that $d = D \xi<2$. 
Using equation \eqref{eq:dCinv} in the functional traces appearing in \eqref{eq:LPA},
for the vacuum term we find
\be
\begin{split}
 \f{1}{2\k^d}  \widetilde\Tr\left[\k \f{d}{d \k} C^{-1}\cdot C  \right] &=  \xi \k^{2-d} \int_p \f{1}{p^2+\k^2}
=   \f{ \xi  }{ (4\pi)^{\f{D\xi}{2}} \, \Gamma(D\xi/2) } \int_0^{+\infty} \diff s \, \f{s^{\f{D\xi}{2}-1}}{s+1} \\
& = \f{ \xi   \, \pi }{(4\pi)^{\f{D\xi}{2}} \,\Gamma(D\xi/2) \sin(\pi D\xi/2) } = \xi +O(\xi^2)\;.
\end{split}
\ee
For the other term, assuming that $\p^2 \tilde{V}/\p \tilde{\phi}^2\equiv \tilde{V}''  >-1$, we find  
\be \label{eq:one-loop}
\begin{split}
 \f{1}{2\k^d}  & \widetilde\Tr\left[\k \f{d}{d \k} C^{-1}\cdot \left( C^{-1} + \f{\p^2 V}{\p \phi^2 }  \right)^{-1}  \right] 
= \xi  \int_{\tilde{p}} \f{(\tilde{p}^2+1)^{\xi-1}}{(\tilde{p}^2+1)^{\xi}+ \tilde{V}'' }\\
& =   \f{ \xi  }{(4\pi)^{\f{D\xi}{2}} \,\Gamma(D\xi/2) }  \left( \int_0^{1} \diff s \, \f{s^{\f{D\xi}{2}-1}}{1+\tilde{V}'' } 
+\int_0^{1} \diff s \, s^{\f{D\xi}{2}-1} \Bigg( \f{(s+1)^{\xi-1}}{(s+1)^{\xi}+\tilde{V}'' } - \f{1}{1+\tilde{V}'' }  \right) 
\\ &\qquad\qquad\qquad 
+ \int_1^{+\infty} \diff s \, s^{\f{D\xi}{2}-1}  \f{(s+1)^{\xi-1}}{(s+1)^{\xi}+\tilde{V}'' } \Bigg) \\
& =  \f{ \xi  }{(4\pi)^{\f{D\xi}{2}} \,\Gamma(D\xi/2) }  \left( \f{2}{D\xi} \, \f{1}{1+\tilde{V}'' } + \text{``regular at } \xi=0\text{"} \right) 
=  \f{\xi}{1+ \tilde{V}'' }+O(\xi^2)\;.	
\end{split}
\ee
Plugging these expressions into the LPA equation \eqref{eq:LPA}, we are led to
\be \label{eq:tropicLPA-k}
\k \f{\p}{\p\k} \tilde{V}(\tilde{\phi}) +  \xi \left( D  - \f{D-2}{2} \tilde{\phi} \f{\p}{\p\tilde{\phi}} \right) \tilde{V}(\tilde{\phi})  = \xi \left( \left( 1 + \f{\p^2 \tilde{V}}{\p \tilde{\phi}^2 }  \right)^{-1}  -1 \right) +O(\xi^2)\;.
\ee
Lastly, changing the running variable to $\m=\k^\xi$, using $\k\,\p/\p\k = \xi \m\,\p/\p\m$, and dividing the equation by $\xi$, we arrive in the $\xi\to 0$ limit at \eqref{eq:tropicLPA}.
\end{proof}

Remarkably, the equation \eqref{eq:tropicLPA} looks like the standard form of the LPA equation obtained with the Litim cutoff, see equation \eqref{eq:LPA-Litim}, with the replacement $d\to D$ and $\D_\phi\to (D-2)/2$. 
The latter replacements are easily explained by the double-scaling relation characterizing the tropical limit.
Concerning the matching of the right-hand side, the technical reason for that is simple: in the tropical limit we have $ \hat{\tilde{C}}^{-1}\to 1$, thus coinciding with the dimensionless inverse covariance obtained from \eqref{eq:Litim} in the domain $p^2<\k^2$, to which the step function in the numerator of the functional trace restricts the integration; then, in both cases the full propagator   $(1+ \tilde{V}'')^{-1}$ factors out of the functional trace, and one is left with the trace of $\k \f{d}{d \k} C^{-1}$, which produces just a constant. The latter is different in the tropical limit and in the Litim case at general $d$, but it can be absorbed by a simultaneous rescaling of potential and field, and thus we end with the same result.
It is not clear to us if there is any deeper reason behind this result.

From the above derivation, we notice that equation \eqref{eq:tropicLPA} also holds for more general choices of IR cutoff, and UV regularization. All we need is that in the tropical limit, $\hat{C}^{-1}\to 1$, and that 
\be
\int_p \k \f{d}{d \k} \hat{C}(p)^{-1} = \xi \, c + O(\xi^2) \;,
\ee
for some constant $c$.
These conditions are satisfied by both the simple cutoff \eqref{eq:C} and the Litim cutoff \eqref{eq:Litim}.
In the next section, we will consider a more general class of cutoffs that share the same property.

\

Equation \eqref{eq:tropicLPA} is the fundamental result of this section.
Next, in order to connect more precisely to the LPA-like equations appearing in \cite{Borinsky:2025stz,Balduf:2025idm}, we want to parametrize the potential in terms of some couplings and thus transform the derivative of the potential with respect to $\m$ into derivatives with respect to the couplings.
There are at least three possible choices for such a parametrization: one in terms of bare couplings, one in terms of all the Wilsonian effective couplings, and one in terms of the renormalized couplings associated to the (renormalizable) bare theory.
Notice that in the latter case the theory is assumed to be parametrized only in terms of relevant and marginal couplings, while in the Wilsonian picture we let all the effective couplings (relevant, marginal or irrelevant) run independently.

We begin with the bare couplings,
for which we have the following simple result.

\begin{corollary}[Tropical LPA with bare couplings] \label{prop:bareLPA}
Assume that the bare action in \eqref{eq:Z} has the form 
\be
S_I[\vph] = \sum_{n\in I} \f{\l'_n}{n!} \int \vph^n
\ee
with $\k$-independent dimensionful bare couplings $\l'_{n}$, and $I\subseteq \mathbb{N}\backslash \{1\}$.
Assume also that the dimensionless effective potential, at fixed $\tilde{\phi}$, depends on $\k$ only via its dependence on the dimensionless bare couplings $\l_n=\k^{n\D_\phi-d} \l'_n$, and that $\p \tilde{V}/\p\l_n<\infty$, $\forall n\in I$.
Then, the tropical LPA equation  \eqref{eq:tropicLPA} reduces to
\be \label{eq:Borinsky-prop}
\left(\sum_{n\in I}   \left( n \f{D-2}{2} - D\right) \l_n \f{\p}{\p \l_n}  +   D  - \f{D-2}{2} \tilde{\phi} \f{\p}{\p\tilde{\phi}} \right) \tilde{V}(\tilde{\phi})  = \left( 1 + \f{\p^2 \tilde{V}}{\p \tilde{\phi}^2 }  \right)^{-1}  -1  \;.
\ee
 \end{corollary}

\begin{proof}
The result follows trivially from the assumption that $\tilde{V}(\tilde{\phi})$ has no explicit $\k$-dependence, and the fact that $\l_n=\m^{n\f{D-2}{2} - D} \l'_n$ and $\p \l'_n/\p\m = 0$.
\end{proof}

We have thus recovered Borinsky's equation \eqref{eq:Borinsky} from the tropical limit of the LPA.
However, the assumption about the $\k$-dependence of the potential is a strong one, and it turns out to be slightly tricky in the presence of marginal couplings, as we argue below.
Moreover, in the FRG setting the bare parametrization is not very convenient, and in the present case it is not even related to an initial condition for the flow, because we have not implemented a regularization such that $C\to 0$ for $\k\to\L$, with $\L$ a  UV cutoff.

Therefore, we now switch to a parametrization in terms of Wilsonian effective couplings, which is more standard in the FRG context.
This is captured by the following corollary of Theorem~\ref{th:tropLPA}, containing a third version of the tropical LPA equation.

\begin{corollary}[Tropical LPA with Wilsonian effective couplings]
Assuming that the potential $\tilde{V}(\tilde{\phi})$ can be expanded in powers of $\tilde{\phi}$, 
\be \label{eq:poly-exp}
\tilde{V}(\tilde{\phi}) = \sum_{n\geq 0} \f{g_n}{n!} \tilde{\phi}^n \;,
\ee
the tropical LPA equation  \eqref{eq:tropicLPA} reduces to
\be \label{eq:BP-Wilson}
\left(\sum_{n\geq 0}   \beta_n(g)    \f{\p}{\p g_n} +   D  - \f{D-2}{2} \tilde{\phi} \f{\p}{\p\tilde{\phi}} \right) \tilde{V}(\tilde{\phi})  = \left( 1 + \f{\p^2 \tilde{V}}{\p \tilde{\phi}^2 }  \right)^{-1}  -1  \;,
\ee
where
\be
 \beta_n(g) \equiv \m \f{d  g_n}{d\m} \;.
\ee
\end{corollary} 

\begin{proof}
The result follows straightforwardly by chain rule from the hypothesis \eqref{eq:poly-exp} in combination with the equation \eqref{eq:tropicLPA}.
\end{proof}

The effective couplings $g_n$ are essentially the (dimensionless) vertex functions $\G^{(n)}$ evaluated at zero momentum, and thus they are not the same as the $\l_n$ in \eqref{eq:Borinsky}, which are bare couplings.
The LPA equation  \eqref{eq:BP-Wilson}, in combination with the expansion \eqref{eq:poly-exp}, can be used to obtain the beta functions for the $g_n$ couplings:
\be \label{eq:beta}
\beta_n(g)   = -  (D -n \f{D-2}{2} )  g_n +  \left[\f{\p^n }{\p \tilde{\phi}^n }   \left( \left( 1 + \f{\p^2 \tilde{V}}{\p \tilde{\phi}^2 }  \right)^{-1}  -1 \right)\right]_{\tilde{\phi}=0}  \;.
\ee
The term linear in $ g_n$ is the tree-level contribution, coming from the canonical dimension of the couplings, while the rest captures the loop-level contributions.
Notice that in the tropical limit the standard beta functions are of order $\xi$,
$\bar{\beta}_n(g) \equiv \k d g_n/d\k = \xi\, \beta_n(g)$.

Equation \eqref{eq:BP-Wilson}  resembles the $N=1$ case of the differential equation for the renormalized Green functions of the quartic $O(N)$ model at $D=4-2\eps$, derived by Balduf and Panzer in \cite{Balduf:2025idm},
but it is not equivalent. Indeed, only the beta function for the quartic and quadratic couplings $g_4$ and $g_2$ appear  in the Balduf-Panzer equation, because as usual in the standard perturbative treatment of a renormalizable theory, the higher-$n$ proper vertices $g_n$ are parametrized in terms of the few relevant or marginal renormalized couplings.
We make such statement precise in the following corollary of Theorem~\ref{th:tropLPA}, containing our fourth and last version of the tropical LPA equation, which again follows straightforwardly from the hypothesis and equation  \eqref{eq:tropicLPA}.

\begin{corollary}[Tropical LPA with renormalized couplings]\label{cor:renorm}
Assume that the potential $\tilde{V}(\tilde{\phi})$ can be parame-trized in terms of renormalized couplings $g^r_n$ associated to the bare interactions $\vph^n$, for $n=2,\ldots,\nb$. Moreover, assume that $D=\f{2\nb}{\nb-2}-2\eps$, with $\eps\gtrsim 0$, so that the theory is renormalizable and close to or at its upper critical dimension. 
Then, the tropical LPA equation  \eqref{eq:tropicLPA} reduces to
\be \label{eq:BP}
\left(\sum_{n=2}^{\nb}   \beta^r_n(g^r)    \f{\p}{\p g^r_n} +   \f{2\nb}{\nb-2}-2\eps  - (\f{2}{\nb-2}-\eps) \tilde{\phi} \f{\p}{\p\tilde{\phi}} \right) \tilde{V}(\tilde{\phi})  = \left( 1 + \f{\p^2 \tilde{V}}{\p \tilde{\phi}^2 }  \right)^{-1}  -1  \;,
\ee
where $\beta^r_n(g^r) \equiv \m \f{d  g^r_n}{d\m}$,  for $n=2,\ldots,\nb$.
\end{corollary}

For $\nb=4$ and $g^r_3=0$, the equation \eqref{eq:BP} coincides precisely with the $N=1$ case of Theorem 3 in \cite{Balduf:2025idm}.\footnote{\label{foot:notation}For clarity, the dictionary between our conventions and those of \cite{Balduf:2025idm} is $g^r_4=g$, $g^r_2=m^2$, $\beta^r_4=\b$, $\b^r_2=-2-\g_m$, and $\tilde{V}=-\bar\cG_{\cR}$.}
The latter was obtained assuming that $S_I[\vph] = \sum_{n=2,4} \f{\l'_n}{n!} \int \vph^n$, and using the fact that such model is renormalizable at $D=4$ and super-renormalizable at $D<4$; the effective potential then depends just on the two renormalized versions of $\l'_2$ and $\l'_4$, namely $g^r_2$ and $g^r_4$. Such renormalized couplings are not uniquely defined, as they could be defined in different renormalization schemes, such as minimal subtraction or momentum subtraction, but equation \eqref{eq:BP} takes always the same form.
With our notations, the momentum subtraction scheme amounts to identifying the renormalized couplings with the $g_2$ and $g_4$ appearing in the expansion \eqref{eq:poly-exp}. For the other Wilson effective couplings we have in this case
\be \label{eq:quartic-cases}
g_n = \begin{cases}
0 \;, & \text{for } \, n \; \text{odd},\\
g_n(g^r_2,g^r_4) \;, & \text{for } \, n\; \text{even}, \; n\neq 2,4.
\end{cases} 
\ee

Equation \eqref{eq:BP} generalizes the $N=1$ equation of Balduf and Panzer to the case of renormalizable polynomial interactions of order $\nb$, with or without $\mathbb{Z}_2$ symmetry $\tilde{\phi}\to-\tilde{\phi}$. The critical dimension $D_{\nb}=\f{2\nb}{\nb-2}$, at which the model is just renormalizable, is determined as usual by demanding that the highest monomial $\vph^{\nb}$ is marginal, i.e.\ it has canonical dimension equal to $d$ (or $D$, in units of $\m=\k^{\xi}$).

\

Comparing equation \eqref{eq:BP} and equation \eqref{eq:Borinsky-prop} we notice something interesting.
The renormalized couplings $g^r_n$ can be constructed as functions of the dimensionless bare couplings $\l_n=\k^{n\D_\phi-d} \l'_n$, and in presence of UV cutoff $\L$, we would expect that $g^r_n=g^r_n(\{\l_i\},\k/\L)$, and thus
\be
\k \f{d g^r_n}{d\k}  = \sum_{i\in I} \k \f{d \l_i}{d\k} \f{\p g^r_n}{\p \l_i} + \k \f{\p g^r_n}{\p\k} \Big|_{\{\l_i\}} = \xi \sum_{i\in I} \left( i \f{D-2}{2} - D\right) \l_i \f{\p g^r_n}{\p \l_i} + \k \f{\p g^r_n}{\p\k} \Big|_{\{\l_i\}}\;,
\ee
where the $\{\l_i\}$ subscript in the derivative means that this is done at constant dimensionless bare couplings.
However, in the analytical regularization assumed above there is no UV cutoff $\L$, and in the absence of other dimensionful parameters, the effective couplings can depend on $\k$ only through the $\l_n$. 
Therefore, we have
\be \label{eq:iff-condition}
\k \f{\p g^r_n}{\p\k} \Big|_{\{\l_i\}} = 0 \;,
\ee
and thus we can obtain \eqref{eq:Borinsky-prop} directly from \eqref{eq:BP-Wilson}.

Nevertheless, the equation \eqref{eq:Borinsky-prop} for the bare coupling should be employed with some care.
In the case that the bare action  contains a marginal coupling $\l_n$ (e.g.\ $n=4$ at $D=4$), something strange happens, namely the $ \f{\p \tilde{V}}{\p \l_n} $ term apparently disappears. 
The reason is that in this case the effective action cannot be written as a function of the bare coupling, because then it is divergent. Rather, we need to introduce a UV regularization, and use a renormalization scheme.
If we choose a UV cutoff $\L$, then \eqref{eq:iff-condition} will be violated and \eqref{eq:BP-Wilson} does not imply \eqref{eq:Borinsky-prop}, or in other words, the hypothesis of Corollary~\ref{prop:bareLPA}, according to which  the effective potential depends on $\k$ only via the dimensionless bare couplings, is violated.
If instead we choose dimensional regularization, taking $D=4-2\eps$, we notice that $-2\eps \l_4 \f{\p g^r_4}{\p \l_4} $ does not vanish for $\eps\to 0$ because of poles in $\eps$ inside $g^r_4(\l_4)$, which lead to $\l_4 \f{\p g^r_4}{\p \l_4}=-\f{\b^r_4}{2\eps}$ \cite{Balduf:2025idm}; in this case, it is the hypothesis that $\p \tilde{V}/\p\l_n<\infty$ in Corollary~\ref{prop:bareLPA} that is violated.
In conclusion, it is preferable to use \eqref{eq:BP} or \eqref{eq:BP-Wilson} over \eqref{eq:Borinsky-prop}.

Incidentally, we notice that ignoring the renormalization problem and taking $D=4$ and $\l_n=\l_4 \d_{n4}$ in  \eqref{eq:Borinsky-prop}, the $\m\f{\p \tilde{V}}{\p\m}$ term in \eqref{eq:tropicLPA} drops out completely, leading to the LPA fixed-point equation in four dimensions. This is not surprising: if it was not for the need to regularize and renormalize it, the purely quartic model would be a scale invariant theory at $d=4\xi$.
However, such fixed-point equation is known to have only one global solution, namely the trivial one $\tilde{V}(\tilde{\phi})=0$ (e.g.\ \cite{Codello:2012sc,Hellwig:2015woa}). All other solutions hit a singularity at a finite value of the dimensionless $\tilde{\phi}$, and they are unacceptable, because this means that at fixed dimensionful $\phi$ they become singular at a finite value of $\m$.
In relation to equation \eqref{eq:Borinsky-prop}, such result seems consistent with the observation that without renormalization we are forced to take $\l_4=0$ in order to avoid divergences.

\

\paragraph{$O(N)$ model.} Theorem~\ref{th:tropLPA} is easily generalizable to the multiscalar case with $O(N)$ symmetry.
We simply consider a (dimensionless) potential  $U(\r)$ depending on the invariant $\r\equiv \f12 \sum_{a=1}^N \tilde{\phi}_a^2$, and take care of inverting the matrix $\d_{ab}+\p_a \p_b U(\r)=\d_{ab} (1+U'(\r)) + \tilde{\phi}_a \tilde{\phi}_b U''(\r)$.
The latter has the eigenvector $\tilde{\phi}_b$, with eigenvalue $1+U'(\r) + 2\r U''(\r)$, and $N-1$ eigenvectors orthogonal to $\tilde{\phi}_b$, all with eigenvalue $1+U'(\r)$. Everything else proceeds analogously to the $N=1$ case.
Therefore, in the tropical limit, the analogue of the LPA equation \eqref{eq:LPA} reduces to
\be \label{eq:tropicLPA-ON}
  \left( \m \f{\p}{\p\m} + D  - (D-2) \r\f{\p}{\p \r} \right) U(\r)  =   \f{N-1}{1 + U'(\r)  } +  \f{1}{1 + U'(\r) + 2 \r U''(\r) }   -N  \;,
\ee
which is the well-known LPA equation for $O(N)$ models, with Litim cutoff \cite{Litim:2002cf,Codello:2014yfa}.
In the case of quartic bare interaction, the analogue of Corollary~\ref{cor:renorm} leads to the same differential equation as that of Theorem~3 in \cite{Balduf:2025idm}, up to some simple redefinitions (see footnote~\ref{foot:notation}).

\

\section{Tropicalization of the full Wetterich equation}
\label{sec:tropicW-genCutoff}

In the previous section we have recovered the partial differential equations of  \cite{Borinsky:2025stz,Balduf:2025idm}, starting from the LPA equation  \eqref{eq:LPA}.
However, according to the derivation in \cite{Borinsky:2025stz,Balduf:2025idm}, based on an analysis of Feynman diagrams, such equations are exact in the $\xi\to 0$ limit. Then, 
it should also be possible to prove that the LPA equation becomes exact  in such limit, i.e.\ that the full Wetterich equation consistently reduces to  \eqref{eq:tropicLPA} at $\xi\to 0$.
In this section we are going to show that this is indeed the case, and that it is true for a more general class of cutoff choices.

\subsection{FRG equations for the proper vertices and derivative expansion}
\label{sec:DE}

As we stressed below \eqref{eq:LPA}, assuming that the effective action has no derivative terms, i.e.\ it is given purely by a local effective potential, does not lead to an exact solution of the Wetterich equation, because the presence of the potential inevitably generates derivative terms.

First of all, we decompose the effective action as
\be \label{eq:VplusGammaDer}
\G[\phi]=\int_x V(\phi) + \G_{\text{der}}[\phi] \;,
\ee 
with the second term containing all the derivative terms and no local potential part, i.e.\ it is such that $\G_{\text{der}}[\phi=\text{const.}]=0$.
We want to answer the following question: is it consistent to set $\G_{\text{der}}[\phi]=0$ in the Wetterich equation also at nonconstant $\phi$ in the limit $\xi\to 0$?

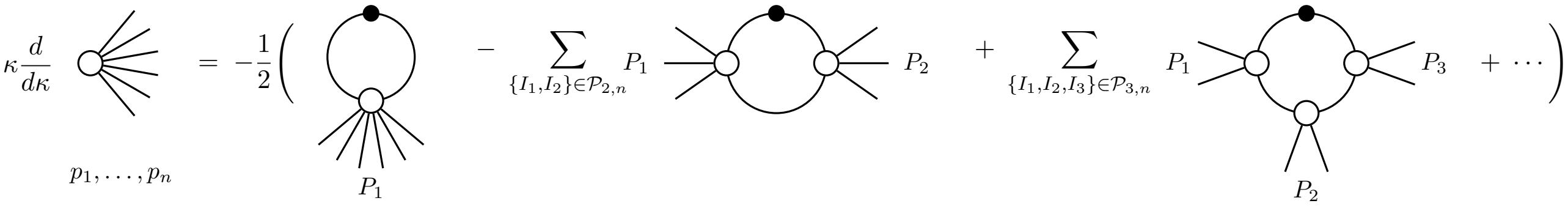
\begin{figure}[ht!]
\begin{center}
\scalebox{0.75}{
\begin{tikzpicture}[scale=0.9,
  every node/.style={font=\normalsize},
  vtx/.style={circle,draw,thick,fill=white,minimum size=3.5mm,inner sep=0pt},
  dot/.style={circle,fill=black,inner sep=0pt,minimum size=2.4mm},
  leg/.style={thick},
  loop/.style={thick}
]

\node at (-2.0,0) {$\displaystyle \kappa \frac{d}{d\kappa}$}; 
\node[vtx] (i) at (-1,0) {};
  \foreach \a in {10,30,50,-10,-30,-50}
    \draw[leg] (i) -- ++(\a:1.1);
     \node at (-0.5,-1.8) {\small $p_1,\ldots,p_n$};

 \node at (1.5,0) {$= \; -\dfrac{1}{2} \Bigg($};

\begin{scope}[shift={(3.5,0)}]
 
  \draw[loop] (0,0.1) circle (0.7);
  \node[vtx] (v) at (0,-0.6) {};
  \node[dot] at (0,0.8) {};
  \foreach \a in {220,240,260,280,300,320}
    \draw[leg] (v) -- ++(\a:1.1);
  \node at (0,-2.0) {\small $P_1$};
\end{scope}

\begin{scope}[shift={(10,0)}]
  \node at (-3.6,0) {$-\;\displaystyle\sum_{\{I_1,I_2\}\in\mathcal{P}_{2,n}}$};
  \draw[loop] (0,0) circle (0.8);
  \node[vtx] (l) at (180:0.8) {};
  \node[vtx] (r) at (0:0.8) {};
  \node[dot] at (90:0.8) {};
  \foreach \a in {145,180,215}
    \draw[leg] (l) -- ++(\a:1.0);
  \foreach \a in {35,0,-35}
    \draw[leg] (r) -- ++(\a:1.0);
  \node at (-2.25,0) {\small $P_1$};
  \node at (2.25,0) {\small $P_2$};
\end{scope}

\begin{scope}[shift={(18.5,0)}]
  \node at (-3.9,0) {$+\;\displaystyle\sum_{\{I_1,I_2,I_3\}\in\mathcal{P}_{3,n}}$};
  \draw[loop] (0,0) circle (0.8);
  \node[vtx] (a) at (0:0.8) {};
  \node[vtx] (b) at (180:0.8) {};
  \node[vtx] (c) at (270:0.8) {};
  \node[dot] at (90:0.8) {};
  \foreach \a in {20,-20}
    \draw[leg] (a) -- ++(\a:1.0);
  \foreach \a in {160,200}
    \draw[leg] (b) -- ++(\a:1.0);
  \foreach \a in {-70,-110}
    \draw[leg] (c) -- ++(\a:1.0);
  \node at (-2.05,0) {\small $P_1$};
  \node at (2.05,0) {\small $P_3$};
  \node at (0,-2.05) {\small $P_2$};
\end{scope}

\node at (22,0) {$+\;\cdots \Bigg)$};

\end{tikzpicture}
}
\end{center}
\caption{Graphical representation of equation \eqref{eq:flow_Gamma-der_explicit} without the local subtraction. The white blobs represent the proper vertices $\hat\Gamma^{(n_i)}$, with an arbitrary number of external legs, associated to external momenta, shown for pictorial purposes. The black dot represents $ \kappa \frac{d}{d\kappa}C^{-1}$, and the internal lines in the loop represent the full propagator $G(Q_i)$.}
\label{fig:vertex-flow}
\end{figure}

Recalling the definition of proper vertices in \eqref{eq:vertex-expansion}, we see that the condition $\G_{\text{der}}[\phi=\text{const.}]=0$ is equivalent to
\be
\hat\Gamma^{(n)}(0,\ldots,0) = \f{\p^n V}{\p\phi^n}\big|_{\phi=0} \;,
\ee
and therefore, using \eqref{eq:redVertices}, the flow equation for the derivative part of the reduced proper vertices can be written as
\be \label{eq:flow_Gamma-der}
\begin{split}
\k \f{d}{d\k} \hat\Gamma_{\text{der}}^{(n)} &(p_1,\ldots,p_{n-1},-\sum_{j=1}^{n-1} p_j)  = 
\k \f{d}{d\k} \hat\Gamma^{(n)}(p_1,\ldots,p_{n-1},-\sum_{j=1}^{n-1} p_j) - \k \f{d}{d\k} \hat\Gamma^{(n)}(0,\ldots,0)  
\\
&= \f12  \int_{p_n} \left[\f{\d^n }{\d \hat{\phi}(p_1) \cdots  \d \hat{\phi}(p_n)}   \int_q \k \f{d}{d \k} \hat{C}(q)^{-1} \left( \left( \hat{C}^{-1} +  \hat\G^{(2)}[\hat{\phi}]  \right)_{q,-q}^{-1}  -\hat{C}(q) \right) \right]_{\hat{\phi}=0} \\
&\quad - \f12  \int_{p_n}  \left[\f{\d^n }{\d \hat{\phi}(0) \cdots  \d \hat{\phi}(0) \d \hat{\phi}(p_n)}  \int_q \k \f{d}{d \k} \hat{C}(q)^{-1} \left( \left( \hat{C}^{-1} +  \hat\G^{(2)}[\hat{\phi}]  \right)_{q,-q}^{-1}  -\hat{C}(q) \right) \right]_{\hat{\phi}=0} 
\;,
\end{split}
\ee
where we have introduced the field-dependent proper vertex
\be
\hat\Gamma^{(2)}[\hat\phi](q_1,q_2) = \sum_{n\geq 0} \frac{(2\pi)^d}{n!} \int_{p_1,\ldots, p_n} \hat\Gamma^{(n+2)}(q_1,q_2,p_1,\ldots,p_n) \hat\phi(p_1) \cdots \hat\phi(p_n) \,\delta\left(q_1+q_2+\sum_{i=1}^n p_i \right)  \;.
\ee
For $n>0$, the functional derivatives on  the right-hand side of  \eqref{eq:flow_Gamma-der} can be evaluated via a functional variation of the multivariate Fa\`a di Bruno formula, giving (e.g.\  \cite{Morris:1993qb,Kaupuzs:2023tot}):
\be \label{eq:flow_Gamma-der_explicit}
\begin{split}
&\k \f{d}{d\k} \hat\Gamma_{\text{der}}^{(n)} (p_1,\ldots,p_{n-1},-\sum_{j=1}^{n-1} p_j)   \\
&=  \f12  \sum_{m=1}^{n} (-1)^m 
\sum_{  \{I_1,\ldots,I_m\} \in\cP_{m,n} }
 \int_q   \k \f{d}{d \k} \hat{C}(q)^{-1} G(q) \left( \prod_{i=1}^m   \hat\Gamma^{(2+|I_i|)}(Q_{i-1},-Q_i,\{p_k\}_{k\in I_i}) G(Q_i)   \right.
 \\
 &\qquad\qquad\qquad\qquad\qquad\qquad\qquad \left. - \prod_{i=1}^m   \hat\Gamma^{(2+|I_i|)}(q,-q,\{p_k=0\}_{k\in I_i}) G(q) \right)
\\
&= -\f12   \int_q   \k \f{d}{d \k} \hat{C}(q)^{-1} G(q)^2 \Bigg[  \hat\Gamma^{(2+n)}(q,-q,p_1,\ldots,-\sum_{j=1}^{n-1} p_j) -\hat\Gamma^{(2+n)}(q,-q,0,\ldots,0) \\
&  \quad   - \sum_{\{I_1,I_2\}\in\cP_{2,n}} \Big( \hat\Gamma^{(2+|I_1|)}(q,-q-P_1,\{p_k\}_{k\in I_1}) G(q+P_1)  \hat\Gamma^{(2+|I_2|)}(q+P_1,-q,\{p_k\}_{k\in I_2})|_{p_n=-\sum_{j=1}^{n-1} p_j}  \\
& \qquad\qquad   -  \hat\Gamma^{(2+|I_1|)}(q,-q,0,\ldots,0) G(q)  \hat\Gamma^{(2+|I_2|)}(q,-q,0,\ldots,0) \Big)+\ldots \Bigg]
\;.
\end{split}
\ee
Here, $G(q)$ is the full 2-point function, or full propagator,\footnote{The reader might recognize the general expression of the full 2-point function in terms of the free propagator $C$ and the self-energy  $\Sigma(q)=-\hat\G^{(2)}(q,-q)$.}
\be
G(q) = \f{1}{\hat{C}(q)^{-1} + \hat\G^{(2)}(q,-q)}  \;.
\ee
Furthermore, $\cP_{m,n}$ is the set of all ordered partitions of the set $\{1,\ldots,n\}$ into $m$ disjoint non-empty subsets $\{I_1,\ldots,I_m\}$, each of size $|I_i|\geq 1$, and we have defined  $P_j=\sum_{k\in I_j} p_k$, and
$Q_i=q+\sum_{k=1}^{i} P_k$, with $Q_0=Q_m=q$.
See Fig.~\ref{fig:vertex-flow} for a graphical representation of this equation. The chosen conventions for the momenta correspond to incoming external momenta, and counterclockwise-oriented loop momentum in the figure.

We are now ready to answer positively to the question raised just after \eqref{eq:VplusGammaDer}, as we summarize in the following theorem.

\begin{theorem}[Exactness of the LPA in the tropical limit]\label{th:tropWetterich}
Assume that $\G[\phi]=\int_x V(\phi)$, i.e.\ that $\G_{\text{der}}[\phi]=0$, and that $\hat{C}(p)$ is a positive nonincreasing function of $p^2$ that tends to $0$ at infinity, is continuous at $0$ with $\hat{C}(0)=1/\k^{2\xi}$, and  satisfies
\be \label{eq:C-hypotheses}
\lim_{\xi\to 0} \hat{C}(p)=1\;, \qquad  \lim_{\xi\to 0} \f{1}{\xi} \int_p \k \f{d}{d \k} \hat{C}(p)^{-1} =   \int_p  \lim_{\xi\to 0} \f{1}{\xi} \k \f{d}{d \k} \hat{C}(p)^{-1} =  c  \;,
\ee
for an arbitrary constant $c\in\mathbb{R}$. Then the right-hand side of \eqref{eq:flow_Gamma-der} vanishes faster than linearly in $\xi$ in the limit $\xi\to 0$. Therefore, such local potential ansatz for $\G[\phi]$ solves the tropicalized Wetterich equation, 
\be
\lim_{\xi\to 0} \f{1}{\xi}\left(\k \f{d}{d \k} \G[\phi]  - \f12   \Tr\left[\k \f{d}{d \k} C^{-1}\cdot \left( \left( C^{-1} + \f{\d^2 \G}{\d \phi \d \phi}  \right)^{-1}  -C \right) \right] \right) = 0
\;,
\ee
as long as the potential solves the tropicalized LPA equation \eqref{eq:tropicLPA}.
\end{theorem}

\begin{proof}
Given the hypotheses, we want to prove that the right-hand side of \eqref{eq:flow_Gamma-der} is $o(\xi)$ in the $\xi\to 0$ limit, so that $\hat\Gamma_{\text{der}}^{(n)}(p_1,\ldots,p_n)$ (and therefore $\G_{\text{der}}[\phi]$) is not generated by the tropicalized flow.
First, we notice that $\G[\phi]=\int_x V(\phi)$ implies that
\be
\hat\Gamma^{(n)}(p_1,\ldots,p_n) = \f{\p^n V}{\p\phi^n}\big|_{\phi=0} \;,
\ee
which in particular is momentum-independent.
Plugging this into the right-hand side of \eqref{eq:flow_Gamma-der_explicit} it is easy to see that in general the expression does not vanish, due to the dependence of the internal propagators $G(Q_i)$ on the external momenta.
However, due to the first hypothesis in \eqref{eq:C-hypotheses}, in the tropical limit also $G(p)$ becomes a momentum-independent constant, and thus inside the big bracket  of \eqref{eq:flow_Gamma-der_explicit}  the terms evaluated at general $p_1,\ldots,p_n$ cancel exactly with those at zero momentum.
Since this vanishing factor multiplies a term that is of order $\xi$, due to the second hypothesis in  \eqref{eq:C-hypotheses}, then the whole right-hand side of \eqref{eq:flow_Gamma-der_explicit} vanishes faster than $\xi$ for $\xi\to 0$.

Lastly, we remark that in this argument we have taken the limit inside the integral over $q$. This is justified because the monotonicity of the covariance and the ansatz $\G[\phi]=\int_x V(\phi)$ imply the bound (assuming also $\k^{2\xi} +V''(0)>0$)
\be
G(q) \leq  \f{1}{\hat{C}(0)^{-1} + \hat\G^{(2)}(q,-q)} = \f{1}{\k^{2\xi} +  \f{\p^2 V}{\p\phi^2} }\big|_{\phi=0} = G(0) \;.
\ee
The integrand in a typical term of the expansion \eqref{eq:flow_Gamma-der_explicit} is thus bounded in absolute value by a constant times $G(0)^{m+1}\xi^{-1}\kappa\frac{d}{d\kappa}\hat C(q)^{-1}$, whose integral has a finite limit by \eqref{eq:C-hypotheses}, and a standard variant of dominated convergence applies.\footnote{If $|f_\xi|\le g_\xi$, with $f_\xi\to f$, $g_\xi\to g$ pointwise and $\int g_\xi\to\int g<\infty$, then $\int f_\xi\to\int f$  (see the general Lebesgue dominated convergence theorem in \cite{Royden:2010}).}

\end{proof}

\subsection{Perturbative approach}
\label{sec:pert}

As a final element in the bridge we are constructing between tropical QFT and FRG, we are now going to revisit the derivation of the tropical limit based on the parametric expression of Feynman integrals, to show that the 1PI effective action reduces to a local potential in the tropical limit, also for a more general class of cutoff choices than the simple \eqref{eq:C}, in line with the FRG perspective.

We start by rewriting the regularized covariance \eqref{eq:C_K} in Schwinger parametrization as
\be \label{eq:C-Schwinger}
\hat{C}(p) = \f{1}{\G(\xi)} \int_0^{+\infty} d\alpha \, \alpha^{\xi-1} \, \chi(\alpha \k^2, \alpha \L^2;\xi) \, e^{-\alpha p^2} \;,
\ee
for some dimensionless profile $\chi(\alpha \k^2, \alpha \L^2;\xi)\geq 0$ reproducing $K(p^2/\k^2,p^2/\L^2;\xi)$ after integration:\footnote{Notice that the Litim cutoff cannot be represented in this way, due to its non-analyticity at $p^2=\k^2$. Indeed the Schwinger parametrization expresses the covariance as a Laplace transform of the cutoff profile $\chi$, and thus the covariance must be analytic in the domain of convergence of the transform. Moreover, with a positive profile, Bernstein's theorem \cite{widder1941laplace} implies that the covariance \eqref{eq:C-Schwinger} is a completely monotone function of $p^2$, i.e.\ it is infinitely differentiable and $(-1)^n \f{\p^n}{\p (p^2)^n}C(p)\geq 0$ for $n\in\mathbb{N}_0$.}
\be
K(p^2/\k^2,p^2/\L^2;\xi) = \f{1}{\G(\xi)} \int_0^{+\infty} d\alpha \, \alpha^{\xi-1} \, \chi\bigg(\alpha \f{\k^2}{p^2}, \alpha \f{\L^2}{p^2};\xi \bigg) \, e^{-\alpha} \;.
\ee
The conditions on the cutoff function, discussed below  \eqref{eq:C_K}, translate into
\be
\begin{split} 
& \int_0^{+\infty} d\alpha \, \alpha^{\xi-1} \, \chi(\alpha , \alpha \L^2/\k^2;\xi) = \G(\xi) f(\k/\L;\xi) > 0\;, \qquad f(0;\xi)=1 \;, \\
& \lim_{\alpha\L^2 \to 0} \alpha^{-\g} \chi(\alpha \k^2, \alpha \L^2;\xi) = 0 \;, \qquad \forall \g\in\mathbb{R} \;, \; \xi>0 \;,\\
&\lim_{ \substack{\k\to 0 \\ \L\to \infty} } \chi(\alpha \k^2, \alpha \L^2;\xi) = 1 \;.
\end{split}
\ee

We now ask ourselves what further conditions should we demand on $\chi(\alpha\k^2,\alpha\L^2;\xi)$ in order to ensure that the hypotheses \eqref{eq:C-hypotheses} of Theorem~\ref{th:tropWetterich} are satisfied.
First, we notice that due to the prefactor $1/\G(\xi)=\xi+O(\xi^2)$, the covariance $\hat{C}(p)$ can only stay finite in the tropical limit if the integral over $\alpha$ has a simple pole at $\xi=0$. 
Supposing that the large-$\alpha$ part of the integral remains convergent in the limit, thanks to the IR cutoff or to the $e^{-\alpha p^2}$ factor,
the pole at $\xi=0$  must necessarily be ascribed to the behavior of the integrand near $\alpha=0$.
However, since the UV regularization associated to the cutoff $\L>0$ by construction regularizes the behavior at $\alpha\sim 0$ (second condition above), in order to achieve a pole we must require that in the limit $\xi\to 0$ the UV regularization is washed away:
\be \label{eq:cutoff-limit}
\lim_{\xi\to 0} \chi(\alpha \k^2, \alpha \L^2;\xi) = \tilde{\chi}(\alpha\k^2) \;, 
\qquad \tilde{\chi}(0)=1 \;,
\ee
for a cutoff profile $\tilde{\chi}(x)$ that still satisfies the properties of an IR regulator.
Notice that this condition demands an asymmetric dependence on $\xi$ for the IR and UV cutoffs, and therefore this class of cutoffs cannot satisfy the additivity property mentioned below \eqref{eq:C_K}.
As the UV cutoff is also removed by taking the limit $\L\to\infty$, we might postulate, perhaps too restrictively, that $\chi(\alpha \k^2, \alpha \L^2;\xi) =\hat{\chi}(\alpha \k^2, (\alpha \L^2)^{\xi}/\xi) $, so that $\tilde{\chi}(\alpha\k^2) = \lim_{x\to\infty} \hat{\chi}(\alpha \k^2,x)$, and where the choice of taking $\alpha\L^2$ to the power $\xi$ is to avoid running into problems when we will take the limit inside the integral (see below).

The removal of the UV cutoff in the $\xi\to 0$ limit might cause some problems in perturbation theory at some critical values of $D$, that depend on the choice of bare interaction, as we discussed above. In such case, one needs to employ analytic regularization, as in \cite{Balduf:2025idm}.
However, as we have seen before,  the absence of a UV cutoff is harmless for the Wetterich equation, where the functional trace remains finite even when removing the UV cutoff.

Going back to \eqref{eq:C-Schwinger}, with the restricted class of cutoff profile introduced above, making the change of variable $\alpha=y^{1/\xi}$, and taking the $\xi\to 0$ limit, we verify that indeed
\be
\begin{split}
\lim_{\xi\to 0} \hat{C}(p) &= \lim_{\xi\to 0} \f{1}{\xi \G(\xi)} \int_0^{+\infty} dy \, \hat{\chi}(y^{1/\xi} \k^2, (y^{1/\xi} \L^2)^{\xi}/\xi) \, e^{-y^{1/\xi} p^2}  
= \int_0^1 dy \,  \tilde{\chi}(0) = 1\;,
\end{split}
\ee
where we used 
\be
\lim_{\xi\to 0} y^{1/\xi}  = \begin{cases}
0 &\text{if } y\in[0,1) \\
1 &\text{if } y=1\\
+\infty &\text{if } y>1 \;.
\end{cases}
\ee

Next, we look at the second hypothesis in \eqref{eq:C-hypotheses}, which, taking into account the first one and assuming that we can take the limit inside the integral, can be restated as
\be
\lim_{\xi\to 0} \f{1}{\xi} \int_p \k \f{d}{d \k} \hat{C}(p) = \lim_{\xi\to 0} \int_p \int_0^{+\infty} d\alpha \, \alpha^{\xi-1} \, \k \f{d}{d \k}\tilde{\chi}(\alpha\k^2)\, e^{-\alpha p^2} = -  c \;.
\ee
Exchanging the integrals and using the chain rule for the derivative, and taking the limit, we obtain
\be \label{eq:cutoff-der-condition}
\lim_{\xi\to 0} \f{2\k^2}{(4\pi)^{\xi D/2}}  \int_0^{+\infty} d\alpha \, \alpha^{\xi(1- D/2)} \, \tilde{\chi}'(\alpha\k^2) = 2\k^2  \int_0^{+\infty} d\alpha \,  \tilde{\chi}'(\alpha\k^2) = -  2  \;,
\ee
i.e.\ $c=2$, and hence this is not an independent condition on the cutoff profile.
Notice that this is a special case of the usual FRG assumption that the scale derivative of the IR-regulated (inverse) covariance should provide both IR and UV finiteness of the functional trace.

Having assessed what kind of properties we need for the cutoff profile in Schwinger parametrization, we now want to make contact with the proof of tropicalization from \cite{Borinsky:2025stz}.
First, we recall that in Schwinger parametrization, the IR-regulated Feynman integral of a 1PI graph $G$, with $|E_G|$ edges and $L(G)$ loops, and $n$ external (amputated) legs, reads (e.g.\ \cite{Weinzierl:2022eaz})
\be \label{eq:I-Schwinger}
I_{G}^\xi(p_1,\ldots,p_n)=\frac{1}{\Gamma(\xi)^{|E_G|}\, (4\pi)^{L(G) D \xi/2}}\int_{0}^{\infty}\left(\prod_{e\in E_G}d\alpha_e\,\alpha_e^{\xi-1}\, \tilde{\chi}(\alpha_e\kappa^2)\right)\; \f{ e^{-\cF_G^0(\alpha)/\cU_G(\alpha)}}{\cU_G(\alpha)^{\xi D/2}} \;.
\ee
Here, the Symanzik polynomials are as in Section~\ref{sec:TQFT}, except for $\cF_G^0(\alpha)$ being defined without the mass term, i.e.\
\be
\cF_G^0(\alpha) = \sum_{F \subset G} p(F)^2 \prod_{e\notin F}\alpha_e \;.
\ee

We also need the following definition of  the Hepp bound \cite{Panzer:2019yxl,Salvatori:2025oib,Borinsky:2025stz}
\be \label{eq:HeppBound}
\cH_D(G)=\int_{[0,1]^{|E_G|}} \f{\prod_{e\in E_G} dz_e}{ \mathcal{U}^{\rm tr}(z)^{D/2} }  \;,
\ee
where we recall that the tropical approximation of the first Symanzik polynomial reads 
\be
\mathcal{U}^{\rm tr}(z) = \max_{T}\prod_{e\notin T}z_e \;.
\ee
Depending on the value of $D$ and the graph topology, the Hepp bound could be singular. This is made evident by rewriting it as a purely combinatorial formula \cite{Panzer:2019yxl,Balduf:2025idm}:
\be \label{eq:HeppBound-omega}
\cH_D(G)= \sum_{\s\in S_{|E_G|}} \f{1}{ \omega_D(G_1^\s) \cdots \omega_D(G_{|E_G|}^\s) } \;,
\ee
where $\{\s\in S_{|E_G|} \}$  are the $|E_G|!$ permutations of the edges of $G$, and $G_n^\s=\{\s(1),\ldots,\s(n)\}\subset G$ the subgraph formed by the first $n$ edges in the permutation $\s$.
Whenever one of the superficial degrees of divergence $\omega_D(G_n^\s)$ vanishes, the Hepp bound is divergent.
In fact, the integral definition \eqref{eq:HeppBound} diverges also when any  $\omega_D(G_n^\s)$ is negative, because the integrand is positive, hence a negative result in \eqref{eq:HeppBound-omega} must be the result of analytic continuation.
Such divergences are related to the discussion above about the UV cutoff.

We can now formulate the following generalization of Proposition~5 in\cite{Borinsky:2025stz}.

\begin{theorem}[Tropical limit of Feynman integrals with IR cutoff]\label{th:tropFeynm}
Let $I_{G}^\xi(p_1,\ldots,p_n)$ be defined as in \eqref{eq:I-Schwinger},
where the function $\tilde\chi:[0,\infty)\to[0,1]$ is nonincreasing, is continuous at $0$ with $\tilde\chi(0)=1$, and tends to $0$ at infinity sufficiently fast, in particular such that it satisfies  $\int_0^\infty \tilde\chi(x)\,dx<\infty$.
Then, for any $D$ and $G$ such that $\cH_D(G)<\infty$, we have
\be \label{eq:tropFeynm}
  \lim_{\xi\to0} I_{G}^\xi(p_1,\ldots,p_n) = \cH_D(G) \;.
\ee
The limit depends only on the topology of $G$ (through its spanning trees) and on $D$. It is independent of the external momenta, of $\kappa$, and of the choice of the cutoff profile $\tilde\chi$, as long as the latter satisfies the hypotheses above.
\end{theorem}

\begin{proof} 
The proof parallels that in \cite{Borinsky:2025stz}, but it differs from that because of the presence of the more general IR cutoff, which in particular prevents us from going  from Schwinger to Feynman parametrization, and hence the ratio $\cF_G/\cU_G$ is in an exponential, rather than appearing to the power $\xi \omega_D(G)$.

We make the change of variables $\alpha_e=\k^{-2}\,y_e^{1/\xi}$. Then the integration measure for each edge changes as $\alpha_e^{\xi-1}d\alpha_e=\k^{-2\xi} \, dy_e/\xi$, and using $\xi\,\Gamma(\xi)=\Gamma(1+\xi)$, we obtain
\be
  I_{G}^\xi(p_1,\ldots,p_n)=\frac{\k^{-2\xi\omega_D(G)}}{\Gamma(1+\xi)^{|E_G|}\, (4\pi)^{L(G) D \xi/2}}\int_{0}^{\infty} \prod_{e\in E_G} dy_e\;\Phi_\xi(y) \;,
\ee
where we defined (replacing $p(F)^2\to p(F)^2/\k^2$ in $\cF_G^0$)
\be
  \Phi_\xi(y)= \cU_G(y^{1/\xi})^{-\xi D/2}\,e^{-\cF_G^0(y^{1/\xi})/\cU_G(y^{1/\xi})}\prod_e\tilde{\chi}\big(y_e^{1/\xi}\big)\;.
\ee
Since the prefactor goes to one for $\xi\to 0$, it suffices to show that $\int\Phi_\xi\to \cH_D(G)$.
We already know from Section~\ref{sec:TQFT} that $\cU_G(y^{1/\xi})^{\xi} \to \cU_G^{\rm tr}(y)$, hence we are left to deal with the exponential, the cutoff profile, and the integration domain.

Consider the cutoff profile first. Outside the set of measure zero where some $y_e=1$, we have:
\be
 \lim_{\xi\to0}  \tilde{\chi}(y_e^{1/\xi}) = 
\begin{cases}
1 & \text{if } y_e<1\,,\\
0 & \text{if } y_e>1 \,.
\end{cases}
\ee
Therefore, in the $\xi\to 0$ limit, the product of cutoff profiles becomes an indicator function supported on the cube $[0,1]^{|E_G|}$:
\be
\prod_e\tilde{\chi}\big(y_e^{1/\xi}\big) \to \mathbf 1_{[0,1]^{|E_G|}}(y) \;.
\ee

Next, we look at the exponential. Every spanning $2$-forest $F$ becomes a spanning tree $T_{e_0}=F\cup\{e_0\}$ when one connecting edge $e_0$ is added, and thus
\be
  \prod_{e\notin F}\alpha_e=\alpha_{e_0}\prod_{e\notin T_{e_0}}\alpha_e\leq \Big(\sum_e\alpha_e\Big)\cU_G(\alpha) \;,
\ee
where the inequality holds because $\prod_{e\notin T_{e_0}}\alpha_e$ is one of the non-negative terms of $\cU_G(\alpha)$, so it is at most $\cU_G(\alpha)$, and of course $\alpha_{e_0}\leq \sum_e\alpha_e$.
Summing over the $N_2(G)$ two-forests of $G$, and using $p(F)^2\geq 0$, gives
\be
  0\leq \frac{\cF_G^0(\alpha)}{\cU_G(\alpha)}\leq N_2(G)\, p(F)_{\max}^2 \sum_e\alpha_e .
\ee
Consequently, $0<e^{-\cF_G^0/\cU_G}\leq 1$ for all $\xi$. If $y_e<1$ for all $e$, as enforced by the limit of the cutoff profile, then $\alpha_e=\k^{-2}\,y_e^{1/\xi}\to0$, and thus $e^{-\cF_G^0/\cU_G}\to1$. 

Putting things together, we find that, for almost every $y$,
\be
  \Phi_\xi(y)\;\longrightarrow\;\big(\cU_G^{\rm tr}(y)\big)^{-D/2}\,\mathbf 1_{[0,1]^{|E_G|}}(y) \;,
\ee
thus establishing \eqref{eq:tropFeynm}:
\be
  \lim_{\xi\to0}\int_{0}^{\infty} \prod_{e\in E_G} dy_e\;\Phi_\xi(y) =\int_{[0,1]^{|E_G|}}\prod_{e\in E_G} dy_e\; \big(\cU_G^{\rm tr}(y)\big)^{-D/2} = \cH_D(G) \;.
\ee

Lastly, we need to show that indeed the limit can be taken inside the integral, which we do by dominated convergence. 
First, we note that for $y_e>1$ and $\xi\le1$ we have $y_e^{1/\xi}\geq y_e$, so monotonicity of $\tilde\chi$ gives $\tilde\chi(y_e^{1/\xi})\leq\tilde\chi(y_e)$. 
Moreover, it is easy to verify that $\cU_G(y^{1/\xi})^{\xi} \geq \cU_G^{\rm tr}(y) \geq \cU_G^{\rm tr}(1_S,y_{S^c})$, 
where we introduced the sets $S=\{e\in E_G:y_e>1\}$ and $S^c=E_G-S$, and we used the compact notation $1_S= \{y_e= 1\}_{e\in S}$ and $y_{S^c}=\{y_e\}_{e\in S^c}$.
We thus  have a dominating function $\bar\Phi(y)$,
\be
  \Phi_\xi(y)\leq \big(\cU_G^{\rm tr}(1_S,y_{S^c})\big)^{-D/2}\, \prod_{e\in S}\tilde\chi(y_e) \equiv \bar\Phi(y)\;,
\ee
and we can easily show that it is integrable.
Letting $a=\int_1^\infty\tilde\chi(y)\,dy<\infty$, then
\be
\int_{0}^{\infty} \prod_{e\in E_G} dy_e\;\bar\Phi(y) \; = \;
  \sum_{S\subseteq E_G}a^{|S|}\int_{[0,1]^{|S^c|}} \Big(\prod_{e\in S^c} dy_e \Big) \, (\cU_G^{\rm tr}(1_S,y_{ S^c}))^{-D/2}
  \;\le\;(1+a)^{|E_G|}\, \cH_D(G) \;.
\ee
The last inequality holds because $(\cU_G^{\rm tr}(1_S,y_{S^c}))^{-D/2}\leq (\cU_G^{\rm tr}(y_S,y_{S^c}))^{-D/2}$ for $y_S\in[0,1]^S$, and integrating over $y_S$ in the intermediate step gives volume $1$. As by hypothesis $\cH_D(G)<\infty$, the dominating function is therefore integrable.
By dominated convergence, we conclude that it is legitimate to take the limit inside the integral.

\end{proof}

\

We have thus shown that any Feynman integral of a generic 1PI graph becomes momentum-independent in the tropical limit,
and thus by \eqref{eq:trop-Gamma-n} so do the full proper vertices.
Therefore, as discussed at the end of Section~\ref{sec:TQFT}, the effective action reduces to the integral of a local potential, and thus Theorem~\ref{th:tropFeynm} is the perturbative counterpart of Theorem~\ref{th:tropWetterich}. And indeed, since the result of the tropical limit is independent of the precise shape of $\tilde\chi$, one could proceed from here as in  \cite{Borinsky:2025stz,Balduf:2025idm} to rederive the LPA equation satisfied by the tropical effective action.

\section{Conclusions}
\label{sec:concl}

In this paper we have studied the interplay between tropicalization and functional renormalization group. 
In particular, we have clarified the relation between the Borinsky equation \eqref{eq:Borinsky} and the LPA equation,
and we have proved that indeed the full Wetterich equation reduces to the LPA equation in the tropical limit.
Such proof was obtained directly from the FRG equations in Theorem~\ref{th:tropWetterich}, and by a generalization of Borinsky's perturbative argument in Theorem~\ref{th:tropFeynm}.

We notice that the hypotheses of Theorem~\ref{th:tropWetterich} are less restrictive than those of Theorem~\ref{th:tropFeynm}.
In particular, the former allow for the Litim cutoff or regulators including also a UV cutoff, while the latter do not.
This suggests that there is probably room for generalizing  Theorem~\ref{th:tropFeynm} further.

On the other hand, while Theorem~\ref{th:tropWetterich} is a clear statement about the tropical limit of the Wetterich equation, the latter's link to the bare theory and its perturbative expansion is less clear in the absence of a UV cutoff.
What we mean is that in the absence of a finite UV-cutoff scale $\L$ and a choice of regularized covariance such that $\lim_{\k\to\L}\hat{C}(p) = 0$, it is hard to identify the initial conditions for the FRG flow with a bare action. This is known as the reconstruction problem.
Nevertheless, it is not difficult to go in the other direction, i.e.\ from the formal functional integral, or from perturbation theory with dimensional regularization, to the Wetterich equation.

We conclude by mentioning one possible future direction, the one that is perhaps the most pressing from the FRG point of view. It would be important to understand how to turn the tropical limit into a tropical expansion, that is, how to systematically include corrections from a nonvanishing $\xi$.
From perturbation theory, the expansion in $\xi$ looks rather unwieldy, but hopefully the FRG perspective could help in constructing it.


\paragraph{Acknowledgments.}
I am grateful to Michael Borinsky for bringing his work \cite{Borinsky:2025stz} to my attention, and for the related email exchange, which motivated this work.
I also thank Paul Balduf and Erik Panzer for useful discussions, 
and Jamie Nassar for collaboration at the early stages of this project.

\paragraph{AI statement.} This work was carried out mostly in the old-fashioned way. AI tools were used only for a final proofreading, and for help with the figure and the dominated convergence arguments.






\begin{thebibliography}{10}

\bibitem{Borinsky:2025stz}
M.~Borinsky, \emph{{Tropicalized quantum field theory and global tropical
  sampling}}, \href{https://doi.org/10.1007/s00023-026-01695-y}{\emph{Ann.
  Henri Poincar\'e} (2026) }
  [\href{https://arxiv.org/abs/2508.14263}{{\ttfamily 2508.14263}}].

\bibitem{Wilson:1973jj}
K.~G. Wilson and J.~B. Kogut, \emph{{The Renormalization group and the epsilon
  expansion}}, \href{https://doi.org/10.1016/0370-1573(74)90023-4}{\emph{Phys.
  Rept.} {\bfseries 12} (1974) 75}.

\bibitem{Delamotte:2007pf}
B.~Delamotte, \emph{{An introduction to the nonperturbative renormalization
  group}}, \href{https://doi.org/10.1007/978-3-642-27320-9_2}{\emph{Lect. Notes
  Phys.} {\bfseries 852} (2012) 49}
  [\href{https://arxiv.org/abs/cond-mat/0702365}{{\ttfamily
  cond-mat/0702365}}].

\bibitem{Rosten:2010vm}
O.~J. Rosten, \emph{{Fundamentals of the Exact Renormalization Group}},
  \href{https://doi.org/10.1016/j.physrep.2011.12.003}{\emph{Phys. Rept.}
  {\bfseries 511} (2012) 177}
  [\href{https://arxiv.org/abs/1003.1366}{{\ttfamily 1003.1366}}].

\bibitem{Dupuis:2020fhh}
N.~Dupuis, L.~Canet, A.~Eichhorn, W.~Metzner, J.~M. Pawlowski, M.~Tissier
  et~al., \emph{{The nonperturbative functional renormalization group and its
  applications}},
  \href{https://doi.org/10.1016/j.physrep.2021.01.001}{\emph{Phys. Rept.}
  {\bfseries 910} (2021) 1} [\href{https://arxiv.org/abs/2006.04853}{{\ttfamily
  2006.04853}}].

\bibitem{Wetterich:1992yh}
C.~Wetterich, \emph{{Exact evolution equation for the effective potential}},
  \href{https://doi.org/10.1016/0370-2693(93)90726-X}{\emph{Phys. Lett.}
  {\bfseries B301} (1993) 90}
  [\href{https://arxiv.org/abs/1710.05815}{{\ttfamily 1710.05815}}].

\bibitem{Morris:1993qb}
T.~R. Morris, \emph{{The Exact renormalization group and approximate
  solutions}}, \href{https://doi.org/10.1142/S0217751X94000972}{\emph{Int. J.
  Mod. Phys. A} {\bfseries 9} (1994) 2411}
  [\href{https://arxiv.org/abs/hep-ph/9308265}{{\ttfamily hep-ph/9308265}}].

\bibitem{Morris:1994ki}
T.~R. Morris, \emph{{On truncations of the exact renormalization group}},
  \href{https://doi.org/10.1016/0370-2693(94)90700-5}{\emph{Phys. Lett. B}
  {\bfseries 334} (1994) 355}
  [\href{https://arxiv.org/abs/hep-th/9405190}{{\ttfamily hep-th/9405190}}].

\bibitem{Morris:1994ie}
T.~R. Morris, \emph{{Derivative expansion of the exact renormalization group}},
  \href{https://doi.org/10.1016/0370-2693(94)90767-6}{\emph{Phys. Lett. B}
  {\bfseries 329} (1994) 241}
  [\href{https://arxiv.org/abs/hep-ph/9403340}{{\ttfamily hep-ph/9403340}}].

\bibitem{Litim:2001up}
D.~F. Litim, \emph{{Optimized renormalization group flows}},
  \href{https://doi.org/10.1103/PhysRevD.64.105007}{\emph{Phys. Rev. D}
  {\bfseries 64} (2001) 105007}
  [\href{https://arxiv.org/abs/hep-th/0103195}{{\ttfamily hep-th/0103195}}].

\bibitem{Litim:2002cf}
D.~F. Litim, \emph{{Critical exponents from optimized renormalization group
  flows}}, \href{https://doi.org/10.1016/S0550-3213(02)00186-4}{\emph{Nucl.
  Phys. B} {\bfseries 631} (2002) 128}
  [\href{https://arxiv.org/abs/hep-th/0203006}{{\ttfamily hep-th/0203006}}].

\bibitem{Ballhausen:2003gx}
H.~Ballhausen, J.~Berges and C.~Wetterich, \emph{{Critical phenomena in
  continuous dimension}},
  \href{https://doi.org/10.1016/j.physletb.2003.12.033}{\emph{Phys. Lett. B}
  {\bfseries 582} (2004) 144}
  [\href{https://arxiv.org/abs/hep-th/0310213}{{\ttfamily hep-th/0310213}}].

\bibitem{Codello:2012sc}
A.~Codello, \emph{{Scaling Solutions in Continuous Dimension}},
  \href{https://doi.org/10.1088/1751-8113/45/46/465006}{\emph{J. Phys. A}
  {\bfseries 45} (2012) 465006}
  [\href{https://arxiv.org/abs/1204.3877}{{\ttfamily 1204.3877}}].

\bibitem{Codello:2012ec}
A.~Codello and G.~D'Odorico, \emph{{O(N)-Universality Classes and the
  Mermin-Wagner Theorem}},
  \href{https://doi.org/10.1103/PhysRevLett.110.141601}{\emph{Phys. Rev. Lett.}
  {\bfseries 110} (2013) 141601}
  [\href{https://arxiv.org/abs/1210.4037}{{\ttfamily 1210.4037}}].

\bibitem{Codello:2014yfa}
A.~Codello, N.~Defenu and G.~D'Odorico, \emph{{Critical exponents of O(N)
  models in fractional dimensions}},
  \href{https://doi.org/10.1103/PhysRevD.91.105003}{\emph{Phys. Rev. D}
  {\bfseries 91} (2015) 105003}
  [\href{https://arxiv.org/abs/1410.3308}{{\ttfamily 1410.3308}}].

\bibitem{Hellwig:2015woa}
T.~Hellwig, A.~Wipf and O.~Zanusso, \emph{{Scaling and superscaling solutions
  from the functional renormalization group}},
  \href{https://doi.org/10.1103/PhysRevD.92.085027}{\emph{Phys. Rev. D}
  {\bfseries 92} (2015) 085027}
  [\href{https://arxiv.org/abs/1508.02547}{{\ttfamily 1508.02547}}].

\bibitem{Mandric:2023hlb}
V.-M. Mandric, T.~R. Morris and D.~Stulga, \emph{{Universal scaling dimensions
  for highly irrelevant operators in the local potential approximation}},
  \href{https://doi.org/10.1103/PhysRevD.108.105003}{\emph{Phys. Rev. D}
  {\bfseries 108} (2023) 105003}
  [\href{https://arxiv.org/abs/2306.14643}{{\ttfamily 2306.14643}}].

\bibitem{Hasenfratz:1985dm}
A.~Hasenfratz and P.~Hasenfratz, \emph{{Renormalization Group Study of Scalar
  Field Theories}}, \href{https://doi.org/10.1016/0550-3213(86)90573-0,
  10.1016/0550-3213(86)90573-0}{\emph{Nucl.Phys.} {\bfseries B270} (1986) 687}.

\bibitem{Felder:1987}
G.~Felder, \emph{{Renormalization Group in the Local Potential Approximation}},
  \href{https://doi.org/10.1007/BF01239018}{\emph{Commun.Math.Phys.} {\bfseries
  111} (1987) 101}.

\bibitem{Ball:1994ji}
R.~D. Ball, P.~E. Haagensen, J.~I. Latorre and E.~Moreno, \emph{{Scheme
  independence and the exact renormalization group}},
  \href{https://doi.org/10.1016/0370-2693(95)00025-G}{\emph{Phys. Lett. B}
  {\bfseries 347} (1995) 80}
  [\href{https://arxiv.org/abs/hep-th/9411122}{{\ttfamily hep-th/9411122}}].

\bibitem{Zumbach:1994vg}
G.~Zumbach, \emph{{The Renormalization group in the local potential
  approximation and its applications to the O(n) model}},
  \href{https://doi.org/10.1016/0550-3213(94)90011-6}{\emph{Nucl. Phys. B}
  {\bfseries 413} (1994) 754}.

\bibitem{Comellas:1997tf}
J.~Comellas and A.~Travesset, \emph{{O (N) models within the local potential
  approximation}},
  \href{https://doi.org/10.1016/S0550-3213(97)00349-0}{\emph{Nucl. Phys. B}
  {\bfseries 498} (1997) 539}
  [\href{https://arxiv.org/abs/hep-th/9701028}{{\ttfamily hep-th/9701028}}].

\bibitem{Balog:2019rrg}
I.~Balog, H.~Chat{\'e}, B.~Delamotte, M.~Marohnic and N.~Wschebor,
  \emph{{Convergence of Nonperturbative Approximations to the Renormalization
  Group}}, \href{https://doi.org/10.1103/PhysRevLett.123.240604}{\emph{Phys.
  Rev. Lett.} {\bfseries 123} (2019) 240604}
  [\href{https://arxiv.org/abs/1907.01829}{{\ttfamily 1907.01829}}].

\bibitem{DePolsi:2020pjk}
G.~De~Polsi, I.~Balog, M.~Tissier and N.~Wschebor, \emph{{Precision calculation
  of critical exponents in the $O(N)$ universality classes with the
  nonperturbative renormalization group}},
  \href{https://doi.org/10.1103/PhysRevE.101.042113}{\emph{Phys. Rev. E}
  {\bfseries 101} (2020) 042113}
  [\href{https://arxiv.org/abs/2001.07525}{{\ttfamily 2001.07525}}].

\bibitem{Morris:2026dlq}
T.~R. Morris, \emph{{Asymptotic behaviour of the derivative expansion in the
  ERG}},  \href{https://arxiv.org/abs/2607.18397}{{\ttfamily 2607.18397}}.

\bibitem{DAttanasio:1997yph}
M.~D'Attanasio and T.~R. Morris, \emph{{Large N and the renormalization
  group}}, \href{https://doi.org/10.1016/S0370-2693(97)00866-6}{\emph{Phys.
  Lett. B} {\bfseries 409} (1997) 363}
  [\href{https://arxiv.org/abs/hep-th/9704094}{{\ttfamily hep-th/9704094}}].

\bibitem{Tetradis:1993ts}
N.~Tetradis and C.~Wetterich, \emph{{Critical exponents from the effective
  average action}},
  \href{https://doi.org/10.1016/0550-3213(94)90446-4}{\emph{Nucl. Phys. B}
  {\bfseries 422} (1994) 541}
  [\href{https://arxiv.org/abs/hep-ph/9308214}{{\ttfamily hep-ph/9308214}}].

\bibitem{Tetradis:1995br}
N.~Tetradis and D.~F. Litim, \emph{{Analytical solutions of exact
  renormalization group equations}},
  \href{https://doi.org/10.1016/0550-3213(95)00642-7}{\emph{Nucl. Phys. B}
  {\bfseries 464} (1996) 492}
  [\href{https://arxiv.org/abs/hep-th/9512073}{{\ttfamily hep-th/9512073}}].

\bibitem{Litim:2016hlb}
D.~F. Litim and E.~Marchais, \emph{{Critical $O(N)$ models in the complex field
  plane}}, \href{https://doi.org/10.1103/PhysRevD.95.025026}{\emph{Phys. Rev.
  D} {\bfseries 95} (2017) 025026}
  [\href{https://arxiv.org/abs/1607.02030}{{\ttfamily 1607.02030}}].

\bibitem{Juttner:2017cpr}
A.~J{\"u}ttner, D.~F. Litim and E.~Marchais, \emph{{Global
  Wilson{\textendash}Fisher fixed points}},
  \href{https://doi.org/10.1016/j.nuclphysb.2017.06.010}{\emph{Nucl. Phys. B}
  {\bfseries 921} (2017) 769}
  [\href{https://arxiv.org/abs/1701.05168}{{\ttfamily 1701.05168}}].

\bibitem{Yabunaka:2018mju}
S.~Yabunaka and B.~Delamotte, \emph{{Why Might the Standard Large $N$ Analysis
  Fail in the O($N$) Model: The Role of Cusps in the Fixed Point Potentials}},
  \href{https://doi.org/10.1103/PhysRevLett.121.231601}{\emph{Phys. Rev. Lett.}
  {\bfseries 121} (2018) 231601}
  [\href{https://arxiv.org/abs/1807.04681}{{\ttfamily 1807.04681}}].

\bibitem{Yabunaka:2021fow}
S.~Yabunaka, C.~Fleming and B.~Delamotte, \emph{{Incompleteness of the large-N
  analysis of the O(N) models: Nonperturbative cuspy fixed points and their
  nontrivial homotopy at finite N}},
  \href{https://doi.org/10.1103/PhysRevE.106.054105}{\emph{Phys. Rev. E}
  {\bfseries 106} (2022) 054105}
  [\href{https://arxiv.org/abs/2104.02744}{{\ttfamily 2104.02744}}].

\bibitem{Panzer:2019yxl}
E.~Panzer, \emph{{Hepp{\textquoteright}s bound for Feynman graphs and
  matroids}}, \href{https://doi.org/10.4171/aihpd/126}{\emph{Ann. Inst. H.
  Poincare D Comb. Phys. Interact.} {\bfseries 10} (2023) 31}
  [\href{https://arxiv.org/abs/1908.09820}{{\ttfamily 1908.09820}}].

\bibitem{Borinsky:2020rqs}
M.~Borinsky, \emph{{Tropical Monte Carlo quadrature for Feynman integrals}},
  \href{https://doi.org/10.4171/aihpd/158}{\emph{Ann. Inst. H. Poincare D Comb.
  Phys. Interact.} {\bfseries 10} (2023) 635}
  [\href{https://arxiv.org/abs/2008.12310}{{\ttfamily 2008.12310}}].

\bibitem{Borinsky:2023jdv}
M.~Borinsky, H.~J. Munch and F.~Tellander, \emph{{Tropical Feynman integration
  in the Minkowski regime}},
  \href{https://doi.org/10.1016/j.cpc.2023.108874}{\emph{Comput. Phys. Commun.}
  {\bfseries 292} (2023) 108874}
  [\href{https://arxiv.org/abs/2302.08955}{{\ttfamily 2302.08955}}].

\bibitem{Balduf:2023ilc}
P.-H. Balduf, \emph{{Statistics of Feynman amplitudes in
  {\ensuremath{\phi}}$^{4}$-theory}},
  \href{https://doi.org/10.1007/JHEP11(2023)160}{\emph{JHEP} {\bfseries 11}
  (2023) 160} [\href{https://arxiv.org/abs/2305.13506}{{\ttfamily
  2305.13506}}].

\bibitem{Borinsky:2025asc}
M.~Borinsky and M.~Fraaije, \emph{{Tropical sampling from Feynman measures}},
  \href{https://doi.org/10.1016/j.cpc.2025.109846}{\emph{Comput. Phys. Commun.}
  {\bfseries 317} (2025) 109846}
  [\href{https://arxiv.org/abs/2504.09613}{{\ttfamily 2504.09613}}].

\bibitem{Salvatori:2025oib}
G.~Salvatori, \emph{{All loop scattering as a sampling problem}},
  \href{https://doi.org/10.1007/JHEP02(2026)196}{\emph{JHEP} {\bfseries 02}
  (2026) 196} [\href{https://arxiv.org/abs/2503.07707}{{\ttfamily
  2503.07707}}].

\bibitem{Giroux:2026tgd}
M.~Giroux, S.~Mizera and G.~Salvatori, \emph{{SubTropica}},
  \href{https://arxiv.org/abs/2604.20954}{{\ttfamily 2604.20954}}.

\bibitem{Borinsky:2026sof}
M.~Borinsky, J.~Radkovski and S.~R. Kannagi, \emph{{Tropical QFT and the
  sine-Gordon model}},  \href{https://arxiv.org/abs/2610.12653}{{\ttfamily
  2610.12653}}.

\bibitem{Moult:2026jol}
I.~Moult and B.~Wang, \emph{{Instanton Structure from 325-Loop 3D $\phi^3$
  Perturbation Theory}},  \href{https://arxiv.org/abs/2610.36025}{{\ttfamily
  2610.36025}}.

\bibitem{Bogner:2010kv}
C.~Bogner and S.~Weinzierl, \emph{{Feynman graph polynomials}},
  \href{https://doi.org/10.1142/S0217751X10049438}{\emph{Int. J. Mod. Phys. A}
  {\bfseries 25} (2010) 2585}
  [\href{https://arxiv.org/abs/1002.3458}{{\ttfamily 1002.3458}}].

\bibitem{Weinzierl:2022eaz}
S.~Weinzierl, \emph{{Feynman Integrals. A Comprehensive Treatment for Students
  and Researchers}}, UNITEXT for Physics. Springer, 2022,
  \href{https://doi.org/10.1007/978-3-030-99558-4}{10.1007/978-3-030-99558-4},
  [\href{https://arxiv.org/abs/2201.03593}{{\ttfamily 2201.03593}}].

\bibitem{Mikhalkin2006Tropical}
G.~Mikhalkin, \emph{Tropical geometry and its applications},  in
  \emph{Proceedings of the {International Congress of Mathematicians}
  ({Madrid}, 2006), {Vol. II}}, (Z{\"u}rich), pp.~827--852, European
  Mathematical Society, (2006),
  \href{https://arxiv.org/abs/math/0601041}{{\ttfamily math/0601041}},
  \href{https://doi.org/10.4171/022-2/40}{DOI}.

\bibitem{MaclaganSturmfels2015}
D.~Maclagan and B.~Sturmfels, \emph{Introduction to Tropical Geometry},
  vol.~161 of \emph{Graduate Studies in Mathematics}. American Mathematical
  Society, Providence, Rhode Island, 2015,
  \href{https://doi.org/10.1090/gsm/161}{10.1090/gsm/161}.

\bibitem{Tourkine:2013rda}
P.~Tourkine, \emph{{Tropical Amplitudes}},
  \href{https://doi.org/10.1007/s00023-017-0560-7}{\emph{Annales Henri
  Poincare} {\bfseries 18} (2017) 2199}
  [\href{https://arxiv.org/abs/1309.3551}{{\ttfamily 1309.3551}}].

\bibitem{Cachazo:2019ngv}
F.~Cachazo, N.~Early, A.~Guevara and S.~Mizera, \emph{{Scattering Equations:
  From Projective Spaces to Tropical Grassmannians}},
  \href{https://doi.org/10.1007/JHEP06(2019)039}{\emph{JHEP} {\bfseries 06}
  (2019) 039} [\href{https://arxiv.org/abs/1903.08904}{{\ttfamily
  1903.08904}}].

\bibitem{Drummond:2019cxm}
J.~Drummond, J.~Foster, {\"O}.~G{\"u}rdogan and C.~Kalousios, \emph{{Algebraic
  singularities of scattering amplitudes from tropical geometry}},
  \href{https://doi.org/10.1007/JHEP04(2021)002}{\emph{JHEP} {\bfseries 04}
  (2021) 002} [\href{https://arxiv.org/abs/1912.08217}{{\ttfamily
  1912.08217}}].

\bibitem{Arkani-Hamed:2019mrd}
N.~Arkani-Hamed, S.~He and T.~Lam, \emph{{Stringy canonical forms}},
  \href{https://doi.org/10.1007/JHEP02(2021)069}{\emph{JHEP} {\bfseries 02}
  (2021) 069} [\href{https://arxiv.org/abs/1912.08707}{{\ttfamily
  1912.08707}}].

\bibitem{Arkani-Hamed:2022cqe}
N.~Arkani-Hamed, A.~Hillman and S.~Mizera, \emph{{Feynman polytopes and the
  tropical geometry of UV and IR divergences}},
  \href{https://doi.org/10.1103/PhysRevD.105.125013}{\emph{Phys. Rev. D}
  {\bfseries 105} (2022) 125013}
  [\href{https://arxiv.org/abs/2202.12296}{{\ttfamily 2202.12296}}].

\bibitem{Arkani-Hamed:2024vna}
N.~Arkani-Hamed, C.~Figueiredo, H.~Frost and G.~Salvatori, \emph{{Tropical
  amplitudes for colored Lagrangians}},
  \href{https://doi.org/10.1007/JHEP05(2025)051}{\emph{JHEP} {\bfseries 05}
  (2025) 051} [\href{https://arxiv.org/abs/2402.06719}{{\ttfamily
  2402.06719}}].

\bibitem{Salvatori:2024nva}
G.~Salvatori, \emph{{The Tropical Geometry of Subtraction Schemes}},
  \href{https://arxiv.org/abs/2406.14606}{{\ttfamily 2406.14606}}.

\bibitem{Balduf:2025idm}
P.-H. Balduf and E.~Panzer, \emph{{Renormalized tropical field theory}},
  \href{https://arxiv.org/abs/2512.21091}{{\ttfamily 2512.21091}}.

\bibitem{Benedetti:2026uwq}
D.~Benedetti, I.~Chevyrev and R.~Gurau, \emph{{From path integral quantization
  to stochastic quantization: a pedestrian's journey}},
  \href{https://arxiv.org/abs/2603.10761}{{\ttfamily 2603.10761}}.

\bibitem{LeGuillou:1990pt}
J.-C. Le~Guillou and J.~Zinn-Justin, eds., \emph{Large-Order Behaviour of
  Perturbation Theory}. North-Holland, Amsterdam, 1990.

\bibitem{Aniceto:2018bis}
I.~Aniceto, G.~Basar and R.~Schiappa, \emph{{A Primer on Resurgent Transseries
  and Their Asymptotics}},
  \href{https://doi.org/10.1016/j.physrep.2019.02.003}{\emph{Phys. Rept.}
  {\bfseries 809} (2019) 1} [\href{https://arxiv.org/abs/1802.10441}{{\ttfamily
  1802.10441}}].

\bibitem{Lodhia:2016fractional}
A.~Lodhia, S.~Sheffield, X.~Sun and S.~S. Watson, \emph{{Fractional Gaussian
  fields: A survey}}, \href{https://doi.org/10.1214/14-PS243}{\emph{Probability
  Surveys} {\bfseries 13} (2016) 1 }
  [\href{https://arxiv.org/abs/1407.5598}{{\ttfamily 1407.5598}}].

\bibitem{Fisher:1972zz}
M.~E. Fisher, S.-k. Ma and B.~Nickel, \emph{Critical exponents for long-range
  interactions},
  \href{https://doi.org/10.1103/PhysRevLett.29.917}{\emph{Phys.Rev.Lett.}
  {\bfseries 29} (1972) 917}.

\bibitem{Lohmann:2017}
M.~Lohmann, G.~Slade and B.~C. Wallace, \emph{{Critical Two-Point Function for
  Long-Range O(n) Models Below the Upper Critical Dimension}},
  \href{https://doi.org/10.1007/s10955-017-1904-x}{\emph{Journal of Statistical
  Physics} {\bfseries 169} (2017) 1132}
  [\href{https://arxiv.org/abs/1705.08540}{{\ttfamily 1705.08540}}].

\bibitem{Benedetti:2020rrq}
D.~Benedetti, R.~Gurau, S.~Harribey and K.~Suzuki, \emph{{Long-range
  multi-scalar models at three loops}},
  \href{https://doi.org/10.1088/1751-8121/abb6ae}{\emph{J. Phys. A} {\bfseries
  53} (2020) 445008} [\href{https://arxiv.org/abs/2007.04603}{{\ttfamily
  2007.04603}}].

\bibitem{Benedetti:2024mqx}
D.~Benedetti, R.~Gurau and S.~Harribey, \emph{{Addendum: Long-range
  multi-scalar models at three loops}},
  \href{https://doi.org/10.1088/1751-8121/adbfe4}{\emph{J. Phys. A} {\bfseries
  58} (2025) 129401} [\href{https://arxiv.org/abs/2411.00805}{{\ttfamily
  2411.00805}}].

\bibitem{Aizenman:1988}
M.~Aizenman and R.~Fernandez, \emph{{Critical exponents for long-range
  interactions}}, \href{https://doi.org/10.1007/BF00398169}{\emph{Lett. Math.
  Phys.} {\bfseries 16} (1988) 39}.

\bibitem{Behan:2023ile}
C.~Behan, E.~Lauria, M.~Nocchi and P.~van Vliet, \emph{{Analytic and numerical
  bootstrap for the long-range Ising model}},
  \href{https://doi.org/10.1007/JHEP03(2024)136}{\emph{JHEP} {\bfseries 03}
  (2024) 136} [\href{https://arxiv.org/abs/2311.02742}{{\ttfamily
  2311.02742}}].

\bibitem{Rong:2024vxo}
J.~Rong, \emph{{Local/Short-range conformal field theories from long-range
  perturbation theory}},  \href{https://arxiv.org/abs/2406.17958}{{\ttfamily
  2406.17958}}.

\bibitem{Zheng:2026eti}
Z.~Zheng, \emph{{The long-range Ising CFT: perturbative and nonperturbative
  approaches}},  \href{https://arxiv.org/abs/2610.25940}{{\ttfamily
  2610.25940}}.

\bibitem{Sak:1973}
J.~Sak, \emph{Recursion relations and fixed points for ferromagnets with
  long-range interactions},
  \href{https://doi.org/10.1103/PhysRevB.8.281}{\emph{Phys. Rev. B} {\bfseries
  8} (1973) 281}.

\bibitem{Brezin:2014}
E.~Brezin, G.~Parisi and F.~Ricci-Tersenghi, \emph{The crossover region between
  long-range and short-range interactions for the critical exponents},
  \href{https://doi.org/10.1007/s10955-014-1081-0}{\emph{J. Stat. Phys.}
  {\bfseries 157} (2014) 855}
  [\href{https://arxiv.org/abs/1407.3358}{{\ttfamily 1407.3358}}].

\bibitem{Behan:2017dwr}
C.~Behan, L.~Rastelli, S.~Rychkov and B.~Zan, \emph{{Long-range critical
  exponents near the short-range crossover}},
  \href{https://doi.org/10.1103/PhysRevLett.118.241601}{\emph{Phys. Rev. Lett.}
  {\bfseries 118} (2017) 241601}
  [\href{https://arxiv.org/abs/1703.03430}{{\ttfamily 1703.03430}}].

\bibitem{Behan:2017emf}
C.~Behan, L.~Rastelli, S.~Rychkov and B.~Zan, \emph{A scaling theory for the
  long-range to short-range crossover and an infrared duality},
  \href{https://doi.org/10.1088/1751-8121/aa8099}{\emph{J.Phys.A} {\bfseries
  50} (2017) 354002} [\href{https://arxiv.org/abs/1703.05325}{{\ttfamily
  1703.05325}}].

\bibitem{Benedetti:2024wgx}
D.~Benedetti, E.~Lauria, D.~Maz\'a\v{c} and P.~van Vliet, \emph{{1d Ising model
  with $1/r^{1.99}$ interaction}},
  \href{https://doi.org/10.1103/PhysRevLett.134.201602}{\emph{Phys. Rev. Lett.}
  {\bfseries 134} (2025) 201602}
  [\href{https://arxiv.org/abs/2412.12243}{{\ttfamily 2412.12243}}].

\bibitem{Benedetti:2025nzp}
D.~Benedetti, E.~Lauria, D.~Maz\'a\v{c} and P.~van Vliet, \emph{{A strong-weak
  duality for the 1d long-range Ising model}},
  \href{https://doi.org/10.21468/SciPostPhys.20.2.029}{\emph{SciPost Phys.}
  {\bfseries 20} (2026) 029}
  [\href{https://arxiv.org/abs/2509.05250}{{\ttfamily 2509.05250}}].

\bibitem{Behan:2025ydd}
C.~Behan, D.~Benedetti, F.~Eustachon and E.~Lauria, \emph{{Long-range minimal
  models}}, \href{https://doi.org/10.1007/JHEP02(2026)001}{\emph{JHEP}
  {\bfseries 02} (2026) 001}
  [\href{https://arxiv.org/abs/2509.26372}{{\ttfamily 2509.26372}}].

\bibitem{ZinnJustin:2002ru}
J.~Zinn-Justin, \emph{{Quantum Field Theory and Critical Phenomena (5th ed.)}},
  vol.~171 of \emph{Internat. Ser. Mono. Phys.} Oxford University Press,
  Oxford, 2021,
  \href{https://doi.org/10.1093/oso/9780198834625.001.0001}{10.1093/oso/9780198834625.001.0001}.

\bibitem{Bagnuls:2000ae}
C.~Bagnuls and C.~Bervillier, \emph{{Exact renormalization group equations. An
  Introductory review}},
  \href{https://doi.org/10.1016/S0370-1573(00)00137-X}{\emph{Phys. Rept.}
  {\bfseries 348} (2001) 91}
  [\href{https://arxiv.org/abs/hep-th/0002034}{{\ttfamily hep-th/0002034}}].

\bibitem{Defenu:2017dec}
N.~Defenu and A.~Codello, \emph{{Scaling solutions in the derivative
  expansion}}, \href{https://doi.org/10.1103/PhysRevD.98.016013}{\emph{Phys.
  Rev. D} {\bfseries 98} (2018) 016013}
  [\href{https://arxiv.org/abs/1711.01809}{{\ttfamily 1711.01809}}].

\bibitem{Defenu:2014bea}
N.~Defenu, A.~Trombettoni and A.~Codello, \emph{{Fixed-point structure and
  effective fractional dimensionality for O$(N)$ models with long-range
  interactions}}, \href{https://doi.org/10.1103/PhysRevE.92.052113}{\emph{Phys.
  Rev. E} {\bfseries 92} (2015) 052113}
  [\href{https://arxiv.org/abs/1409.8322}{{\ttfamily 1409.8322}}].

\bibitem{Benedetti:2026tpa}
D.~Benedetti, F.~Eustachon and O.~Zanusso, \emph{{Critical and multicritical
  Lee-Yang fixed points in the local potential approximation}},
  \href{https://doi.org/10.1007/JHEP05(2026)281}{\emph{JHEP} {\bfseries 05}
  (2026) 281} [\href{https://arxiv.org/abs/2601.15087}{{\ttfamily
  2601.15087}}].

\bibitem{Floerchinger:2026iww}
S.~Floerchinger, \emph{{Second order and secondary functional renormalization
  group flow equations}},  \href{https://arxiv.org/abs/2611.18025}{{\ttfamily
  2611.18025}}.

\bibitem{Kaupuzs:2023tot}
J.~Kaupu{\v{z}}s and R.~V.~N. Melnik, \emph{{Original and modified
  non-perturbative renormalization group equations of the BMW scheme at the
  arbitrary order of truncation}},
  \href{https://doi.org/10.3389/fphy.2023.1182056}{\emph{Front. in Phys.}
  {\bfseries 11} (2023) 1182056}.

\bibitem{Royden:2010}
H.~L. Royden and P.~M. Fitzpatrick, \emph{Real Analysis}. Prentice Hall,
  Boston, 4th~ed., 2010.

\bibitem{widder1941laplace}
D.~V. Widder, \emph{The Laplace Transform}, no.~6 in Princeton Mathematical
  Series. Princeton University Press, Princeton, 1941.

\end{thebibliography}

\addcontentsline{toc}{section}{References}

\providecommand{\href}[2]{#2}\begingroup\raggedright\endgroup


\end{document}